\documentclass{jpp}
\usepackage{graphicx}

\usepackage[utf8]{inputenc}
\usepackage[T1]{fontenc}
\usepackage{amsmath}

\shorttitle{
Guiding center theory with radiation reaction
}
\shortauthor{
F.\ Assunção,
J.\ Joaquim,
P.\ J.\ Bilbao,
L.\ O.\ Silva
}

\title{
The role of classical radiation reaction in a covariant guiding center model
}
\author{
F.\ Assunção\aff{1}\corresp{\email{francisco.assuncao@tecnico.ulisboa.pt}},
J.\ Joaquim\aff{1},
P.\ J.\ Bilbao\aff{2},
L.\ O.\ Silva\aff{1}\corresp{\email{luis.silva@tecnico.ulisboa.pt}}
}

\affiliation{
\aff{1}GoLP/IPFN, Instituto Superior Técnico, Universidade de Lisboa, 1049-001\! Lisboa, Portugal
\aff{2}The Rudolf Peierls Centre for Theoretical Physics, University of Oxford, Oxford\! OX1\! 3NP, UK
}

\begin{document}

\maketitle

\begin{abstract}

Under extreme electrodynamic conditions, such as those found in the magnetospheres of compact objects or laser-plasma experiments, the recoil accelerating charges experience from radiation emission may become comparable to the Lorentz force, leading to new uncharted particle behavior.
In this work, we address the role of classical radiation reaction on single particle motions.
We derive the covariant equations of motion for the guiding center of a charged particle, which includes the leading-order contribution of the Landau-Lifshitz radiation reaction force.
Our findings show that radiation reaction slows down all energy-dependent drift velocities and that the magnetic moment is no longer an adiabatic invariant of motion.
In addition, the second adiabatic invariant is not preserved in a magnetic mirror, leading to the eventual detrapping of charged particles, while the third invariant remains a conserved quantity in the radiative regime.
We further estimate the confinement time of radiating charges in a magnetic mirror configuration.
Our results are supported via numerical simulations.

\end{abstract}

\section{Introduction}
\label{sec:I}

Extreme plasma physics stands at the frontier of plasma physics research \citep{Uzdenski-2019}.
The coupling between relativistic energies, strong electromagnetic fields, and radiative phenomena with collective plasma behavior provides a challenging direction that calls for a better understanding of previously neglected physical processes.
In this work, we examine how classical radiation reaction changes the adiabatic motion of charged particles in inhomogeneous electromagnetic fields.

Recent works have shown that including radiative losses self-consistently exposes new properties of plasmas in the radiation reaction-dominated regime.
In \citet{Hirvijoki-2015-I}, radiation reaction was shown to develop non-monotonic features in runaway electron tails in fusion plasmas, serving as a potential source of bump-on-tail instabilities.
The development of anisotropies in the momentum distribution functions of synchrotron-cooled plasmas was then confirmed to be a general feature of the dissipative nature of radiation reaction \citep{Zhdankin-2023,Bilbao-2023,Bilbao-2024}, which can subsequently trigger and sustain plasma instabilities on both kinetic and fluid timescales \citep{Bilbao-2025,Wierzchucka-2026-II}.
Radiation reaction is therefore an extremely general mechanism, whose importance comes into play in fusion plasmas \citep{Hazeltine-2004,Hirvijoki-2015-I}, astrophysical plasmas \citep{Medvedev-2026,Joaquim-2026-II} or plasma-based acceleration \citep{Cole-2018,Golovanov-2022,Bilbao-2025-II}.

The need to resolve a wide range of fundamental scales in extreme scenarios severely hinders simulations with scale hierarchies comparable to those found in realistic settings, which makes them highly impractical and computationally expensive.
For example, simulations of the magnetospheres of compact objects are usually limited by the fact that these objects harbor ultra-strong magnetic fields \citep{Manchester-2005,Olausen-2014}, resulting in a large separation between the scales defined by the gyro-motion of the plasma particles and the other characteristic scales of the system.
At the polar cap of a radio pulsar, with field strength $B_* \sim 10^{12}\,\mathrm{G}$ at the surface, the cyclotron period of a particle scales with its Lorentz factor as $T_c[3.6 \times 10^{-19}\,\mathrm{s}] \simeq \gamma$, while the Larmor radius scales as $\rho_L[5.7 \times 10 ^{-20}\,\mathrm{cm}] \simeq \gamma v_\perp/c$, where $v_\perp$ is the particle's velocity perpendicular to the magnetic field lines.
$T_c$ and $\rho_L$ are thus a very small fraction of the star's rotational period, $T_* \sim 0.10\,\mathrm{s}$, and radius, $R_* \sim 10^6\,\mathrm{cm}$, respectively.
This scale disparity worsens once synchrotron losses are taken into account.

In these strongly magnetized environments, the guiding center approximation is often employed \citep{Bacchini-2020}, when the specific details of the gyro-motion become unimportant and can be averaged over.
This reduces the trajectory of a particle to the trajectory of its guiding center, freeing simulations from having to resolve $T_c$ and $\rho_L$.
This approximation is valid as long as the electromagnetic fields are 'smooth' when seen by the particles, i.e., when there are no other underlying processes (e.g., turbulence) happening at scales smaller their gyration.
Motivated by this, in this paper, we provide a fully-covariant guiding center formalism that expands upon the works of \citet{Vandervoort-1960} and \citet{Northrop-1963} by including the leading-order contribution of radiation reaction.
Radiation reaction has been previously considered in guiding center theory, but only in non-covariant formulations:
\citet{Hirvijoki-2015-II} derives the guiding center transformation of the radiation reaction force in non-uniform magnetic fields, which was then numerically tested for the dynamics of runaway electrons in tokamak's in \citet{Li-2025} and showed its validity at low energies;
\citet{Medvedev-2026} investigates how particle reflection changes with radiation reaction for infalling plasmas in dipolar fields, using a guiding center formalism.
In both instances, the models provided are tailored towards the problem the articles study.
Here, we derive the complete guiding center equations for a general configuration of the electromagnetic fields, and study the effects added by radiation reaction on the different single particle motions.

We stress that our work focuses solely on the classical regime of radiation reaction, $\chi \ll 1$, where the invariant $\chi = \sqrt{|F^\mu \vphantom{}_{\!\nu} u^\nu|^2} /E_{Sc}$ measures, for a given electron, the ratio between the field strength observed in its instantaneous rest frame and the Schwinger critical field, $E_{Sc} \simeq 4.41 \times 10^{13}\,\mathrm{statV}/\mathrm{cm}$, and therefore parametrizes the relevance of quantum electrodynamic effects on the dynamics of charged particles \citep{Schwinger-1951,Ritus-1985}.
In this regime, the motion of a particle with charge $q$ and mass $m$ is described by the Landau-Lifshitz equations \citep{Landau-Lifshitz-1975}, written in CGS units as
\begin{equation}\label{eq:landau-lifshitz}
\frac{d u}{d \tau}^{\!\mu} = \frac{q}{m c} F^\mu_{\ \nu} u^\nu + \frac{2 q^3}{3 m^2 c^3} \Big\{ u^\eta \partial_\eta F^\mu_{\ \nu} u^\nu + \frac{q}{m c^2} \big( F^\mu_{\ \nu} F^\nu_{\ \eta} u^\eta + u_\sigma F^\sigma_{\ \nu} F^\nu_{\ \eta} u^\eta u^\mu \big) \Big\} ,
\end{equation}
where $\tau$, $x^\mu = (t, x^i)$ and $u^\mu = (\gamma, \gamma v^i/c)$ are respectively the proper time, four-position and four-velocity of the particle, $c$ is the speed of light and $F^\mu \vphantom{}_{\!\nu}$ the electromagnetic field tensor.
Note that, while we assume a flat Cartesian metric throughout this paper, $g_{\mu \nu} = \mathrm{diag}(-1,+1,+1,+1)$, our results can be extended to include general relativistic effects in arbitrary space-time geometries \citep{Joaquim-2026-I}.

This paper is structured as follows: in section \ref{sec:II}, we set up all the necessary formalism in order to derive the covariant guiding center equations.
In section \ref{sec:III}, we interpret the effects of radiation reaction on particle drifts and on magnetic mirrors, while verifying our model against test particle simulations.
The conclusions are drawn in section \ref{sec:IV}.

\section{Guiding center theory with radiation reaction}
\label{sec:II}

While we are ultimately interested in the guiding center equations in a general and inhomogeneous configuration of the electromagnetic fields, we first lay the groundwork for their derivation by presenting the exact solution of the Landau-Lifshitz equation for the case of static and uniform fields.

\subsection{Zeroth-order solution: particle motion in constant fields}

For constant fields, the terms including the field derivatives in equation \eqref{eq:landau-lifshitz} can be discarded, leaving us with the reduced Landau-Lifshitz equation,
\begin{equation}\label{eq:landau-lifshitz-reduced}
\frac{d u}{d \tau}^{\!\mu} = \frac{q}{m c} F^\mu_{\ \nu} u^\nu + \frac{2 q^4}{3 m^3 c^5} \big( F^\mu_{\ \nu} F^\nu_{\ \eta} u^\eta + u_\sigma F^\sigma_{\ \nu} F^\nu_{\ \eta} u^\eta u^\mu \big) .
\end{equation}
The integration of equation \eqref{eq:landau-lifshitz-reduced} is greatly simplified once we project the four-velocity of the particle onto special subspaces defined by the eigenvectors of $F^\mu \vphantom{}_{\!\nu}$ \citep{Li-2021}.
One can easily show that the field tensor has generally four eigenvalues that come in pairs: two real valued, $\pm \mathcal{E}$; and two imaginary valued, $\pm \mathrm{i} \mathcal{B}$, which obey
\begin{equation}
\mathcal{E}^2 = \frac{1}{2} \Big( \sqrt{\mathcal{I}_1^{\ 2} + 4 \mathcal{I}_2^{\ 2}} + \mathcal{I}_1 \Big) \quad \mathrm{and} \quad \mathcal{B}^2 = \frac{1}{2} \Big( \sqrt{\mathcal{I}_1^{\ 2} + 4 \mathcal{I}_2^{\ 2}} - \mathcal{I}_1 \Big) ,
\end{equation}
\noindent
where $\mathcal{I}_1 = E^2 - B^2$ and $\mathcal{I}_2 = \boldsymbol{E} \cdot \boldsymbol{B}$ are Lorentz invariant quantities.
The constants $\mathcal{E}$ and $\mathcal{B}$ can be understood as the strength of the electric and magnetic fields in the reference frame where they are aligned.
As such, the four-velocity can be naturally split into two components, $u^\mu = u_\mathcal{E} \vphantom{}^{\mu} + u_\mathcal{B} \vphantom{}^{\mu}$.
The component $u_\mathcal{E} \vphantom{}^{\mu}$ is the projection of $u^\mu$ onto the subspace formed by the eigenvectors of $F^\mu \vphantom{}_{\!\nu}$ with corresponding eigenvalues $\pm \mathcal{E}$, and thus describes the acceleration of a particle due to an 'effective' electric field, while $u_\mathcal{B} \vphantom{}^{\mu}$ is the projection of $u^\mu$ onto the subspace formed by the remaining eigenvectors of $F^\mu \vphantom{}_{\!\nu}$, describing the gyro-motion of the particle due to an 'effective' magnetic field.

In practice, these components are linear combinations of two eigenvectors with corresponding symmetric eigenvalues, and so they obey the following properties:
\begin{equation}\label{eq:eigenvector-properties}
F^\mu_{\ \nu} F^\nu_{\ \eta} u_\mathcal{E}^{\ \eta} = \mathcal{E}^2 u_\mathcal{E}^{\ \mu} \quad \mathrm{and} \quad F^\mu_{\ \nu} F^\nu_{\ \eta} u_\mathcal{B}^{\ \eta} = - \mathcal{B}^2 u_\mathcal{B}^{\ \mu} .
\end{equation}
Moreover, it is shown in \citet{Li-2021} that they are orthogonal, i.e., $g_{\mu\nu} u_\mathcal{E} \vphantom{}^\mu u_\mathcal{B} \vphantom{}^\nu = 0$.
We can use this property, along with \eqref{eq:eigenvector-properties}, to construct the appropriate projection operators, such that $u_\mathcal{E} \vphantom{}^{\mu} = P_{\mathcal{E}} \vphantom{}^{\mu} \vphantom{}_{\!\nu} u^\nu$ and $u_\mathcal{B} \vphantom{}^{\mu} = P_{\mathcal{B}} \vphantom{}^{\mu} \vphantom{}_{\!\nu} u^\nu$, which leads to
\begin{equation}\label{eq:projection-operators}
P_{\mathcal{E}\ \nu}^{\ \mu} = \frac{\mathcal{B}^2 \delta^\mu_{\ \nu} + F^\mu_{\ \eta} F^\eta_{\ \nu}}{\mathcal{E}^2 + \mathcal{B}^2} \quad \mathrm{and} \quad P_{\mathcal{B}\ \nu}^{\ \mu} = \frac{\mathcal{E}^2 \delta^\mu_{\ \nu} - F^\mu_{\ \eta} F^\eta_{\ \nu}}{\mathcal{E}^2 + \mathcal{B}^2} ,
\end{equation}
where $\delta^\mu\vphantom{}_{\!\nu}$ is the Kronecker delta.
Applying this decomposition to the reduced Landau-Lifshitz equation, Eq.\,\eqref{eq:landau-lifshitz-reduced}, and using the properties written in equation \eqref{eq:eigenvector-properties} yields
\begin{equation}\label{eq:landau-lifshitz-reduced-decomposed}
\frac{d u_\mathcal{E}}{d \tau}^{\!\mu} + \frac{d u_\mathcal{B}}{d \tau}^{\!\mu} = \frac{q}{m c} F^\mu_{\ \nu} \big( u_\mathcal{E}^{\ \nu} + u_\mathcal{B}^{\ \nu} \big) + \omega_R \big( 1 + | u_\mathcal{E}^{\ \nu} |^2 \big) u_\mathcal{E}^{\ \mu} - \omega_R \big( 1 + | u_\mathcal{B}^{\ \nu} |^2 \big) u_\mathcal{B}^{\ \mu} ,
\end{equation}
where we have defined $\omega_R \equiv 2 q^4 (\mathcal{E}^2 + \mathcal{B}^2)/(3 m^3 c^5)$, which acts as a characteristic frequency for radiation damping.
Since the electromagnetic fields are constant, we can then exploit the orthogonality of the special subspaces of $F^\mu \vphantom{}_{\!\nu}$ to decouple equation \eqref{eq:landau-lifshitz-reduced-decomposed} into two nonlinear differential equations, one for each component of the four-velocity,
\begin{subequations}\label{eq:landau-lifshitz-reduced-decoupled}
\begin{align}
\begin{split}
&\frac{d u_\mathcal{E}}{d \tau}^{\!\mu} = \frac{q}{m c} F^\mu_{\ \nu} u_\mathcal{E}^{\ \nu} + \omega_R \big( 1 + | u_\mathcal{E}^{\ \nu} |^2 \big) u_\mathcal{E}^{\ \mu} ,
\end{split}
\\
\begin{split}\label{eq:landau-lifshitz-reduced-decoupled-magnetic}
&\frac{d u_\mathcal{B}}{d \tau}^{\!\mu} = \frac{q}{m c} F^\mu_{\ \nu} u_\mathcal{B}^{\ \nu} - \omega_R \big( 1 + | u_\mathcal{B}^{\ \nu} |^2 \big) u_\mathcal{B}^{\ \mu} .
\end{split}
\end{align}
\end{subequations}

Equations \eqref{eq:landau-lifshitz-reduced-decoupled} can be further simplified by employing the ans\"atze $u_\mathcal{E} \vphantom{}^{\mu} = |u_\mathcal{E} \vphantom{}^{\nu}| w_\mathcal{E} \vphantom{}^{\mu}$ and $u_\mathcal{B} \vphantom{}^{\mu} = |u_\mathcal{B} \vphantom{}^{\nu}| w_\mathcal{B} \vphantom{}^{\mu}$, which separates them into two ordinary differential equations each (one for the 'magnitude', $|u_\mathcal{E} \vphantom{}^\nu| \equiv \sqrt{g_{\mu\nu} u_\mathcal{E} \vphantom{}^\mu u_\mathcal{E} \vphantom{}^\nu}$, and one for the 'direction', $w_\mathcal{E} \vphantom{}^{\mu}$).
Their integration can then be performed directly, yielding the exact solution for the four-velocity of the particle in constant fields, and accounting for radiation reaction,
\begin{equation}\label{eq:four-velocity-solution}
u^\mu (\tau) = \underbrace{\frac{u_{\mathcal{E}0}^{\ \ \mu} \mathrm{cosh} ( \kappa \tau ) + v_{\mathcal{E}0}^{\ \ \mu} \mathrm{sinh} ( \kappa \tau )}{\sqrt{\vphantom{\big|} -| u_{\mathcal{E}0}^{\ \ \nu} |^2 - | u_{\mathcal{B}0}^{\ \ \nu} |^2 \, \mathrm{e}^{-2 \omega_R \tau}}}}_{ = u_{\mathcal{E}}^{\ \mu}(\tau)} + \underbrace{\frac{u_{\mathcal{B}0}^{\ \ \mu} \mathrm{cos} ( \omega \tau ) + v_{\mathcal{B}0}^{\ \ \mu} \mathrm{sin} ( \omega \tau )}{\sqrt{\vphantom{\big|} -| u_{\mathcal{B}0}^{\ \ \nu} |^2 - | u_{\mathcal{E}0}^{\ \ \nu} |^2 \, \mathrm{e}^{2 \omega_R \tau}}}}_{ = u_{\mathcal{B}}^{\ \mu}(\tau)} .
\end{equation}
%||
We introduce the following definitions: $\kappa \equiv q \mathcal{E} / (m c)$ acts as the characteristic frequency for electric field acceleration, while $\omega \equiv q \mathcal{B} / (m c)$ is a generalized relativistic equivalent to the cyclotron frequency; $u_{\mathcal{E}0} \vphantom{}^{\mu} = P_{\mathcal{E}} \vphantom{}^{\mu} \vphantom{}_{\!\nu} u_0 \vphantom{}^{\!\nu}$ and $u_{\mathcal{B}0} \vphantom{}^{\mu} = P_{\mathcal{B}} \vphantom{}^{\mu} \vphantom{}_{\!\nu} u_0 \vphantom{}^{\!\nu}$ are projections of the initial four-velocity of the particle, $u_0 \vphantom{}^{\mu} \equiv u^\mu (0)$, onto the special subspaces of $F^\mu \vphantom{}_{\!\nu}$; and $v_{\mathcal{E}0} \vphantom{}^{\mu} \equiv F^\mu \vphantom{}_{\!\nu} u_{\mathcal{E}0} \vphantom{}^{\nu}/\mathcal{E}$ and $v_{\mathcal{B}0} \vphantom{}^{\mu} \equiv F^\mu \vphantom{}_{\!\nu} u_{\mathcal{B}0} \vphantom{}^{\nu}/\mathcal{B}$ are auxiliary variables.

The exact solution for the four-position of the particle, $x^\mu$, can be directly obtained with the integration of equation \eqref{eq:four-velocity-solution}, but cannot be written in a closed-form expression.
Although $x^\mu$ can be expressed in terms of special functions \citep{iKo-2025}, it is not particularly useful from a theoretical standpoint.
Instead, we first establish some constraints consistent with a guiding center approximation to then come up with an appropriate approximate expression that we can use to derive further analytical results.

\subsection{Validity regime of guiding center theory}

Provided that the characteristic scales governing the variation of the electromagnetic fields, $T \equiv \mathcal{B}/|\partial \mathcal{B}/\partial t|$ and $L \equiv \mathcal{B}/|\partial \mathcal{B}/\partial \boldsymbol{x}|$, are respectively much larger than the cyclotron period, $T_c = 2\pi\gamma/|\omega|$, and Larmor radius of the particle, $\rho_L = \gamma v_\perp/|\omega|$, then the guiding center approximation should provide a simpler way of describing its dynamics in inhomogeneous fields.
In these highly magnetized environments, the gyration of the particle around the magnetic field lines occurs at such short scales that it can be 'averaged out', leaving only the remaining drifting motion of the particle, which is accurately captured solely by the motion of its guiding center.

Formally, \citet{Vandervoort-1960} defines a set of constraints that enforce the slowly-varying fields condition that delimit the validity regime of guiding center theory:
\begin{equation}\label{eq:slowly-varying-fields-condition}
\Big| x_\mathcal{B} \vphantom{}^{\!(0)\eta} \partial_\eta F^\mu_{\ \nu} \Big| \ll \big| F^\mu_{\ \nu} \big| \quad \mathrm{and} \quad \Big| \frac{1}{\omega} \frac{d X}{d \tau}^\eta \partial_\eta F^\mu_{\ \nu} \Big| \ll \big| F^\mu_{\ \nu} \big|,
\end{equation}
where $x_\mathcal{B} \vphantom{}^{\!(0)\mu} = P_{\mathcal{B}} \vphantom{}^{\mu} \vphantom{}_{\!\nu} x^{(0)\nu}$ is the projection of the zeroth-order solution of the four-position (i.e., describing the unperturbed motion of a particle in constant fields) onto the $\pm \mathrm{i} \mathcal{B}$-subspace  of $F^\mu \vphantom{}_{\!\nu}$, and can be interpreted as the four-vector equivalent to the gyro-radius of the particle, while $X^\mu \equiv x^\mu - x_\mathcal{B} \vphantom{}^{\!(0)\mu}$ is the four-position of its guiding center.
The first condition then states that the gyro-motion of the particle occurs in space-time intervals which are much smaller than the characteristic scales over which the fields vary, implying that $T_c \ll T$ and $\rho_L \ll L$, while the second condition states that the particle is able to perform several gyrations before the drifting motion of its guiding center carries it to a region of space where the fields become very different from where it started.
Also, we note that, although not explicitly included in equations \eqref{eq:slowly-varying-fields-condition}, guiding center theory is only applicable in magnetically-dominated systems, where $\mathcal{B}^2 > \mathcal{E}^2$.

The inclusion of radiation reaction in guiding center theory requires one additional constraint: the energy lost to radiation emission during intervals consisting of many gyrations must be negligible when compared to the kinetic energy of the particle, i.e.,
\begin{equation}\label{eq:last-condition}
\frac{P_\mathrm{syn}}{m c^2 |\omega|} = - \frac{1}{|\omega|} \frac{d\gamma}{dt} \simeq \frac{\omega_R}{|\omega|} \Big( \frac{\gamma v_\perp}{c} \Big)^2  \ll \gamma - 1
\end{equation}
where $P_\mathrm{syn}$ is the radiated power from synchrotron emission and $\gamma v_\perp$ is the momentum of the particle perpendicular to the magnetic field.
The constraint \eqref{eq:last-condition} is automatically fulfilled in the classical regime of radiation reaction that we are considering, $\chi \ll 1$.
In turn, this allows us to find an approximate expression for the zeroth-order four-position of the particle, $x^{(0)\mu}$, with the integration of equation \eqref{eq:four-velocity-solution} over proper time intervals fulfilling \eqref{eq:last-condition}.
In these shorter intervals, the denominators of $u_\mathcal{E}\vphantom{}^{\mu}$ and $u_\mathcal{B}\vphantom{}^{\mu}$ can be considered approximately constant, and their integration yields
\begin{equation}\label{eq:four-position-solution}
x^\mu(\tau) \simeq \underbrace{\frac{u_{\mathcal{E}0}^{\ \ \mu} \mathrm{sinh} ( \kappa \tau ) + v_{\mathcal{E}0}^{\ \ \mu} \big( \mathrm{cosh} ( \kappa \tau ) - 1 \big)}{(\kappa/c)\sqrt{\vphantom{\big|} - | u_{\mathcal{E}0}^{\ \ \nu} |^2 - | u_{\mathcal{B}0}^{\ \ \nu} |^2 \, \mathrm{e}^{-2 \omega_R \tau}}}}_{ \simeq x_{\mathcal{E}}^{\ \mu}(\tau)} + \underbrace{\frac{u_{\mathcal{B}0}^{\ \ \mu} \mathrm{sin} ( \omega \tau ) - v_{\mathcal{B}0}^{\ \ \mu} \big( \mathrm{cos} ( \omega \tau ) - 1 \big)}{(\omega/c)\sqrt{-\vphantom{\big|} | u_{\mathcal{B}0}^{\ \ \nu} |^2 - | u_{\mathcal{E}0}^{\ \ \nu} |^2 \, \mathrm{e}^{2 \omega_R \tau}}}}_{ \simeq x_{\mathcal{B}}^{\ \mu}(\tau)} .
\end{equation}

Under the validity regime of guiding center theory, charged particle dynamics can therefore be split into the usual zeroth-order solution that describes particle motion in constant fields, which is outlined in equations \eqref{eq:four-velocity-solution} and \eqref{eq:four-position-solution}, and higher-order perturbations to that motion due to inhomogeneities in the electromagnetic fields, i.e., $u^\mu = u^{(0)\mu} + u^{(1)\mu} + \mathit{O}(\epsilon^2)$, where $\epsilon \equiv | x_\mathcal{B} \vphantom{}^{\!(0)\eta} \partial_\eta | \ll 1$ and acts as a smallness parameter due to the slowly-varying fields condition, in Eqs.\,\eqref{eq:slowly-varying-fields-condition}.
It is also useful to define the four-position and four-velocity of the guiding center of the particle as $X^\mu \equiv x^\mu - x_\mathcal{B} \vphantom{}^{\!(0)\mu}$ and $U^\mu \equiv \frac{1}{c} \frac{dX}{d\tau}^{\!\mu} = u^\mu - u_\mathcal{B} \vphantom{}^{\!(0)\mu}$, respectively.
With all the main definitions and approximations established, the derivation of the covariant guiding center equations follows naturally.

\subsection{First-order covariant guiding center equations}

We can express the electromagnetic field tensor as a series expansion in $\epsilon$ around the guiding center four-position as $F^\mu \vphantom{}_{\!\nu} (x^\sigma) \simeq  F^\mu \vphantom{}_{\!\nu} (X^\sigma) + x_\mathcal{B} \vphantom{}^{\!(0)\eta} \partial_\eta F^\mu \vphantom{}_{\!\nu} (X^\sigma)$.
From now on, all quantities explicitly dependent on $F^\mu \vphantom{}_{\!\nu}$ are to be evaluated at $X^\mu$.
Keeping only first-order terms in $\epsilon$, the Landau-Lifshitz equations can also be expanded as
\begin{align}\label{eq:landau-lifshitz-expanded}
\begin{split}
\frac{d U_{\!\mathcal{E}}}{d \tau}^{\!\mu} + \frac{d u_\mathcal{B}}{d \tau}^{\!(0)\mu} = \frac{q}{m c} F^\mu_{\ \nu} \big( U^{\nu} + u_\mathcal{B} \vphantom{}^{\!(0)\nu} \big) &+ \frac{q}{mc} x_\mathcal{B} \vphantom{}^{\!(0)\eta} \partial_\eta F^\mu_{\ \nu} \big( U^{\nu} + u_\mathcal{B} \vphantom{}^{\!(0)\nu} \big)
\\
+\,\omega_R \big( 1 + | U_{\!\mathcal{E}}^{\ \nu} |^2 \big) U_\mathcal{E}^{\ \mu} &- \omega_R \big( 1 + | U_{\!\mathcal{B}}^{\ \nu} + u_\mathcal{B}\vphantom{}^{(0)\nu} |^2 \big) u_\mathcal{B} \vphantom{}^{(0)\mu} ,
\end{split}
\end{align}
where $U_{\!\mathcal{E}} \vphantom{}^{\mu} = P_{\mathcal{E}} \vphantom{}^{\mu} \vphantom{}_{\!\nu} U \vphantom{}^{\nu}$ and $U_{\!\mathcal{B}} \vphantom{}^{\mu} = P_{\mathcal{B}} \vphantom{}^{\mu} \vphantom{}_{\!\nu} U \vphantom{}^{\nu}$ are projections of the guiding center four-velocity onto the special subspaces of $F^\mu \vphantom{}_{\!\nu}$.
Note that the radiation reaction terms (i.e., those proportional to $\omega_R$) are $\mathit{O}(\epsilon)$, even though they do not involve any field derivatives.
While it is $\epsilon$ that acts as the smallness parameter, the Landau-Lifshitz model already requires the radiation reaction force to be a small correction to the Lorentz force law \citep{Landau-Lifshitz-1975}, which implies that we can consider $\omega_R/\omega \sim \mathit{O}(\epsilon)$.
In this paper, we regard the leading-order contribution of the radiation reaction force as being first-order in $\epsilon$, which is further emphasized by the condition we enforce in \eqref{eq:last-condition}.

The zeroth-order gyro-motion, described analytically by $u_\mathcal{B} \vphantom{}^{\!(0)\mu}$ and $x_\mathcal{B} \vphantom{}^{\!(0)\mu}$ in equations \eqref{eq:four-velocity-solution} and \eqref{eq:four-position-solution}, is not periodic in $\tau$ due to the inclusion of radiation reaction.
However, as hinted in the previous subsection, they can be considered approximately periodic in proper time intervals fulfilling equation \eqref{eq:last-condition}, assured by the classical regime of radiation reaction.
Equation \eqref{eq:landau-lifshitz-expanded} can then be averaged over these intervals, freeing it from all approximately periodic terms:
\begin{equation}\label{eq:landau-lifshitz-averaged}
\frac{d U_{\!\mathcal{E}}}{d \tau}^{\!\mu} = \frac{q}{m c} F^\mu_{\ \nu} U^{\nu} + \frac{q}{mc} \big\langle x_\mathcal{B} \vphantom{}^{\!(0)\eta} \partial_\eta F^\mu_{\ \nu} u_\mathcal{B} \vphantom{}^{\!(0)\nu} \big\rangle + \omega_R \big( 1 + | U_\mathcal{E}^{\ \nu} |^2 \big) U_\mathcal{E}^{\ \mu} .
\end{equation}
The term including the field derivatives in \eqref{eq:landau-lifshitz-averaged} is the net four-force that acts on the guiding center of the particle due to field inhomogeneities, and the angled brackets indicate that this term is to be averaged over the gyro-motion.
In section \ref{sec:AI} of the appendix, we show that this term can be simplified and written in differential form as
\begin{equation}\label{eq:net-four-force-inhomogeneous}
\frac{q}{mc} \big\langle x_\mathcal{B} \vphantom{}^{\!(0)\eta} \partial_\eta F^\mu_{\ \nu} u_\mathcal{B} \vphantom{}^{\!(0)\nu} \big\rangle = - \frac{\mu}{m c} \partial^\mu \mathcal{B} \quad \mathrm{and} \quad \frac{d \mu}{d \tau} = - 2 \omega_R \Big( 1 + \frac{2 \mathcal{B} \mu}{m c^2} \Big) \mu ,
\end{equation}
where $\mu \equiv m c^2 | u_\mathcal{B} \vphantom{}^{\!(0)\nu} |^2 / (2 \mathcal{B})$ is a relativistic equivalent to the zeroth-order magnetic moment of the particle.
Combining \eqref{eq:landau-lifshitz-averaged} and \eqref{eq:net-four-force-inhomogeneous}, we reach the final set of equations describing the trajectory of the guiding center,
\begin{subequations}\label{eq:gc-eom-covariant}
\begin{align}
\begin{split}\label{eq:gc-eom-covariant-U}
&\frac{d U_{\!\mathcal{E}}}{d \tau}^{\!\mu} \!= \frac{q}{m c} F^\mu_{\ \nu} \big( U_{\!\mathcal{E}}^{\ \nu} + U_{\!\mathcal{B}}^{\ \nu} \big) - \frac{\mu}{m c} \partial^\mu \mathcal{B} + \omega_R \big( 1 + | U_{\!\mathcal{E}}^{\ \nu} |^2 \big) U_{\!\mathcal{E}}^{\ \mu} ,
\end{split}
\\
\begin{split}\label{eq:gc-eom-covariant-M}
&\frac{d \mu}{d \tau} = - 2 \omega_R \Big( 1 + \frac{2 \mathcal{B} \mu}{m c^2} \Big) \mu .
\end{split}
\end{align}
\end{subequations}

The only remaining unknown is $U_{\!\mathcal{B}} \vphantom{}^\mu$ in equation \eqref{eq:gc-eom-covariant-U}, which describes the first-order drifting motion of the guiding center in the plane perpendicular to the local direction of the field lines.
Recalling the properties and projection operators of the special subspaces of $F^\mu\vphantom{}_{\!\nu}$, Eqs.\,\eqref{eq:eigenvector-properties} and \eqref{eq:projection-operators}, one can obtain an expression for $U_{\!\mathcal{B}} \vphantom{}^\mu$ from equation \eqref{eq:gc-eom-covariant-U},
\begin{equation}\label{eq:gc-eom-covariant-UB}
U_{\!\mathcal{B}}^{\ \mu} = - \frac{m c}{q \mathcal{B}} \frac{F^\mu_{\ \nu} P_{\mathcal{B}\ \sigma}^{\ \nu}}{\mathcal{B}} \bigg( \frac{d U_{\!\mathcal{E}}}{d\tau}^{\!\sigma} + \frac{\mu}{m c} \partial^\sigma \mathcal{B} \bigg) .
\end{equation}

In the non-radiative limit, where $\omega_R \rightarrow 0$, equations \eqref{eq:gc-eom-covariant} recover \citet{Vandervoort-1960}.
Likewise, our guiding center equations are covariant to first-order in $\epsilon$ in the sense that, given the zeroth-order on-shell condition $|U_{\!\mathcal{E}} \vphantom{}^\nu|^2 + 2 \mathcal{B} \mu / (m c^2) = -1$, it necessarily follows that equations \eqref{eq:gc-eom-covariant-U} and \eqref{eq:gc-eom-covariant-M} obey the following relation:
\begin{equation}\label{eq:on-shell-condition}
\frac{d}{d\tau} \Big( | U_{\!\mathcal{E}}^{\ \nu} |^2 + \frac{2 \mathcal{B} \mu}{m c^2} \Big) = 0 \implies \frac{d U_{\!\mathcal{E}}}{d\tau}^{\!\mu} U_{\!\mathcal{E}\mu} + \frac{1}{m c} \Big( U_{\!\mathcal{E}\mu} \partial^\mu \mathcal{B} \mu + \frac{\mathcal{B}}{c} \frac{d \mathcal{\mu}}{d\tau} \Big) = \mathit{O}(\epsilon^2) ,
\end{equation}

\section{Single particle motions with radiation reaction}
\label{sec:III}

For the following discussion, the guiding center equations are most useful when cast into a non-manifestly covariant form, where the different drift velocities and acceleration terms appear explicitly.
Conveniently, this form is also more well-suited for numerical integration, which we will use to verify the validity of our model.
While we define all relevant quantities in the main text, reaching this form of Eqs.\,\eqref{eq:gc-eom-covariant} still requires some subtle intermediate steps, which are documented in section \ref{sec:AII} of the appendix.

Recalling the properties written in equations \eqref{eq:eigenvector-properties}, it can be shown that if we define the Lorentz factor of the particle as $\gamma \equiv U_{\!\mathcal{E}} \vphantom{}^0$, it follows that $U_{\!\mathcal{E}} \vphantom{}^{i} \boldsymbol{e}_i = \gamma (\boldsymbol{v_E}/c) + \gamma (v_\parallel/c) \boldsymbol{b_*}$, where $\boldsymbol{e}_i$ are a set of basis vectors describing a cartesian coordinate system, $\boldsymbol{v_E}$ is the $\boldsymbol{E} \times \boldsymbol{B}$ drift velocity, and $v_\parallel$ is the parallel velocity of the particle, which is defined with respect to the unit vector $\boldsymbol{b_*}$, that lies along the direction of the magnetic field in a Lorentz-boosted frame comoving with $\boldsymbol{v_E}$.
One can then derive the following identities:
\begin{equation}\label{eq:ExB}
\boldsymbol{v_E} = \frac{c \boldsymbol{E} \times \boldsymbol{B}}{\Gamma_{\!E}\vphantom{}^{2} ( \mathcal{E}^2 + \mathcal{B}^2 )} \quad \mathrm{and} \quad \boldsymbol{b_*} = \frac{\mathcal{B} \boldsymbol{B} + (\boldsymbol{E} \cdot \boldsymbol{B}/\mathcal{B}) \boldsymbol{E}}{\Gamma_{\!E} ( \mathcal{E}^2 + \mathcal{B}^2 )},
\end{equation}
where $\Gamma_{\!E} = 1/\sqrt{1 - (v_E/c)^2}= \sqrt{(B^2 + \mathcal{E}^2)/(\mathcal{E}^2 + \mathcal{B}^2)}$.
Applying these definitions to equations \eqref{eq:gc-eom-covariant}, we can rewrite them in a more elucidative form:
\begin{subequations}\label{eq:gc-eom-non-covariant}
\begin{align}
\begin{split}\label{eq:gc-eom-non-covariant-X}
&\frac{d \boldsymbol{X}}{d t} = v_\parallel \boldsymbol{b_*} + \boldsymbol{v_E} +  \frac{\Gamma_{\!E} m c}{q \mathcal{B}} \boldsymbol{b_*} \times \bigg( \gamma \frac{d \boldsymbol{v_E}}{dt} + \gamma v_\parallel \frac{d \boldsymbol{b_*}}{dt} + \frac{\mu}{\gamma m} \frac{\partial \mathcal{B}}{\partial \boldsymbol{x}} + \frac{\mu \boldsymbol{v_E}}{\gamma m c^2} \frac{\partial \mathcal{B}}{\partial t} \bigg) ,
\end{split}
\\
\begin{split}\label{eq:gc-eom-non-covariant-U}
&\frac{d ( \gamma v_\parallel )}{dt} = \frac{q (\boldsymbol{E} \cdot \boldsymbol{B}/\mathcal{B})}{\Gamma_{\!E} m} - \boldsymbol{b_*} \cdot \bigg( \gamma \frac{d \boldsymbol{v_E}}{dt} + \frac{\mu}{\gamma m} \frac{\partial \mathcal{B}}{\partial \boldsymbol{x}} \bigg) - \omega_R \Big( \frac{2 \mathcal{B} \mu}{m c^2} \Big) v_\parallel ,
\end{split}
\\
\begin{split}\label{eq:gc-eom-non-covariant-M}
&\frac{d \mu}{d t} = - 2\omega_R \Big( 1 +\frac{2 \mathcal{B} \mu}{m c^2} \Big) \frac{\mu}{\gamma} .
\end{split}
\end{align}
\end{subequations}
Equations \eqref{eq:gc-eom-non-covariant} are now parametrized with a common laboratory time, $dt = \gamma d\tau$, where the Lorentz factor was obtained from the zeroth-order on-shell condition, yielding
\begin{equation}\label{eq:lorentz-factor-first-order}
\gamma = \Gamma_{\!E} \sqrt{1 + \Big( \frac{\gamma v_\parallel}{c} \Big)^2 + \frac{2 \mathcal{B} \mu}{m c^2}}.
\end{equation}
Moreover, on the right-hand side of equations \eqref{eq:gc-eom-non-covariant-X} and \eqref{eq:gc-eom-non-covariant-U}, the zeroth-order material derivative appears as the operator $d/d t \equiv \partial/\partial t + v_\parallel \boldsymbol{b_*} \cdot \partial/\partial \boldsymbol{x} + \boldsymbol{v_E} \cdot \partial/\partial \boldsymbol{x}$.

In the limit where $\omega_R \rightarrow 0$, these equations recover \citet{Vandervoort-1960} and \citet{Northrop-1963}.
Besides the inclusion of radiation reaction, the differences between our guiding center equations and previous works' are due to the fact that previous works assume the limiting case of nearly crossed fields, $(\boldsymbol{E} \cdot \boldsymbol{B}) / (E B) \sim \mathit{O}(\epsilon)$, which simplifies equations \eqref{eq:gc-eom-non-covariant}.
This is a fair assumption when studying magnetically-dominated systems where $\mathcal{B}^2 \gg \mathcal{E}^2$ or, for instance, in magnetospheric regions of compact objects which fulfill the force-free condition, i.e., where the surrounding plasma is dense enough to efficiently screen the electric field component parallel to the magnetic field \citep{Goldreich-1969}.
However, in general, the approximation of crossed fields cannot be assumed and our equations, Eqs.\,\eqref{eq:gc-eom-non-covariant} and \eqref{eq:lorentz-factor-first-order}, provide the generalization for arbitrary field configurations and relative field strengths.

In the following subsections, we discuss the effects of radiation reaction on the different particle drifts.
We also consider the special case of the dynamics of charges confined in a magnetic mirror.
To test the accuracy of our model, we provide some example test-particle simulations of the guiding center equations, in Eqs.\,\eqref{eq:gc-eom-non-covariant}, which are then verified against the Landau-Lifshitz equations, in Eq.\,\eqref{eq:landau-lifshitz}.
For numerical integration, we employ an explicit
fourth-order Runge-Kutta algorithm \citep{William-1992}.

\subsection{Effect of radiation reaction on particle drifts}

Equation \eqref{eq:gc-eom-non-covariant-X} describes the temporal evolution of the guiding center, $\boldsymbol{X}$.
The first two terms on the right-hand side of Eq.\,\eqref{eq:gc-eom-non-covariant-X} correspond to the usual zeroth-order motion in constant electromagnetic fields, i.e., the particle moves along the field lines with velocity $v_\parallel \boldsymbol{b_*}$ while experiencing an $\boldsymbol{E} \times \boldsymbol{B}$ drift velocity that is perpendicular to the field lines, $\boldsymbol{v_E} \cdot \boldsymbol{b_*} = 0$.
The remaining terms within round brackets correspond to all other particle drifts that appear in a first-order treatment of guiding center theory, in non-uniform fields.
Namely, the polarization drift, $\boldsymbol{v_P} \propto \boldsymbol{b_*} \times d\boldsymbol{v_E}/dt$, the curvature drift, $\boldsymbol{v_C} \propto \boldsymbol{b_*} \times d\boldsymbol{b_*}/dt$, the gradient drift, $\boldsymbol{v_G} \propto \boldsymbol{b_*} \times \partial\mathcal{B}/\partial\boldsymbol{x}$, and $\boldsymbol{v_S} \propto \boldsymbol{b_*} \times\boldsymbol{v_E} (\partial\mathcal{B}/dt)$ does not have a recognized name in the literature \citep{Chen-1975,Goldston-1995}.

The inclusion of radiation reaction does not result in any novel particle drifts.
To first-order in $\epsilon$, classical radiation reaction only manifests as dissipative terms proportional to $\omega_R$ in equations \eqref{eq:gc-eom-non-covariant-U} and \eqref{eq:gc-eom-non-covariant-M}, viz.,
\begin{equation}\label{eq:radiation-reaction-terms}
\bigg[ \frac{d ( \gamma v_\parallel )}{dt} \bigg]_R = - \omega_R \Big( \frac{2 \mathcal{B} \mu}{m c^2} \Big) v_\parallel \quad \mathrm{and} \quad \bigg[ \frac{d \mu}{d t} \bigg]_R = - 2\omega_R \Big( 1 +\frac{2 \mathcal{B} \mu}{m c^2} \Big) \frac{\mu}{\gamma} .
\end{equation}

The lack of new drifts is not just a consequence of the fact that we considered the leading-order contribution of radiation reaction to be of first order in $\epsilon$ when deriving equations \eqref{eq:gc-eom-covariant}.
\citet{Hirvijoki-2015-II} uses a different approach when including radiation reaction in a guiding center model, resulting in the appearance of additional terms that also do not describe new drift velocities and which, in the context of our work, are $\mathit{O}(\epsilon^2)$ and a small correction to equations \eqref{eq:gc-eom-non-covariant}.
Instead, due to Eq.\,\eqref{eq:radiation-reaction-terms}, $\gamma v_\parallel$ and $\mu$ will generally decrease over time as the particle radiates, leading to a gradual decay of all drift velocities that are explicitly dependent on the particle's energy and/or momentum, with the notable exception being the $\boldsymbol{E} \times \boldsymbol{B}$ drift.

\begin{figure}
\vspace{1em}
\centering
\includegraphics[width=384pt]{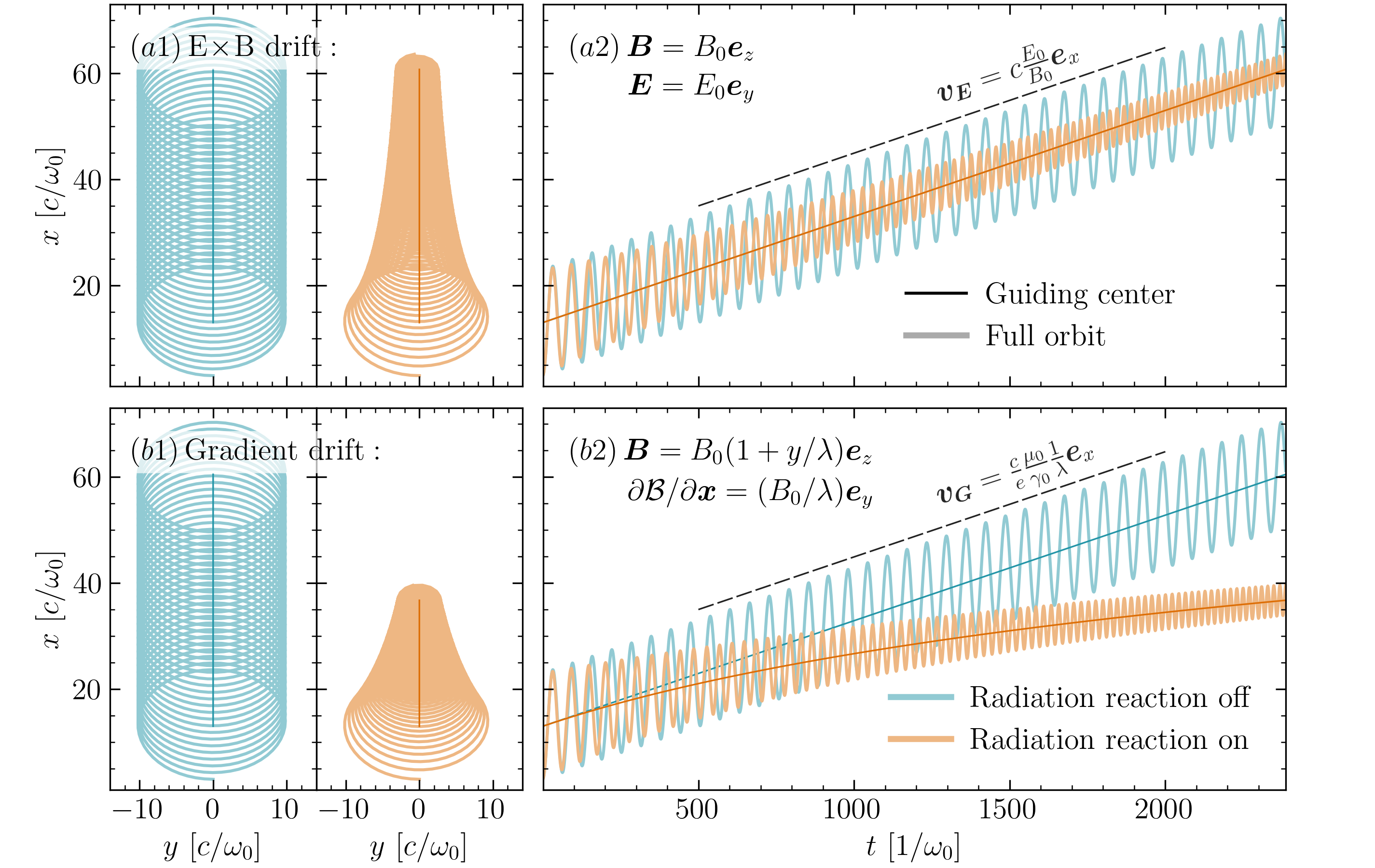}
\caption{
Comparison between the trajectories of two electrons experiencing the $\boldsymbol{E} \times \boldsymbol{B}$ drift (top row) and experiencing the gradient drift (bottom row).
Radiation losses were neglected when integrating the blue trajectories.
The expressions used for the electromagnetic fields in both examples are written on $(a2)$ and $(b2)$, with $E_0 = 2.0 \times 10^{-2} B_0$, $B_0 = 9.1 \times 10^{11} \, \mathrm{G}$ and $\lambda = 2.5 \times 10^2 (c/\omega_0)$, where $\omega_0 \equiv eB_0/(m_e c)$ is the classical electron cyclotron frequency.
All electrons start with the same initial conditions, $\boldsymbol{x} = 3.0 \times 10^0 \boldsymbol{e}_x (c/\omega_0)$ and $\boldsymbol{u} = -1.0\times10^1\boldsymbol{e}_y$.
On the one hand, the $\boldsymbol{E} \times \boldsymbol{B}$ drift remains unchanged with the addition of radiation reaction since it is independent of the particle's energy, which can be seen in $(a2)$.
On the other hand, as depicted in $(b2)$, the gradient drift slows down as the particle radiates due to being proportional to the magnetic moment of the particle, and eventually stops completely as $\omega_R t \rightarrow \infty$ and $\mu \rightarrow 0$.
Other first-order particle drifts (e.g., polarization and curvature drifts) will also decay over time with the addition of radiation reaction, but do not necessarily stop completely as $\omega_R t \rightarrow \infty$.
}
\label{fig:drifts}
\end{figure}

In Figure \ref{fig:drifts}, we showcase the effects of radiation reaction on particle drifts by providing two examples:
in Figure \ref{fig:drifts}.$(a1)$ and \ref{fig:drifts}.$(a2)$, we show the trajectories of two electrons experiencing the $\boldsymbol{E} \times \boldsymbol{B}$ drift in crossed and uniform electromagnetic fields, $\boldsymbol{E} \perp \boldsymbol{B}$.
In Figure \ref{fig:drifts}.$(b1)$ and \ref{fig:drifts}.$(b2)$, we show the trajectories of two electrons experiencing the gradient drift in a non-uniform magnetic field.
In both cases, all electrons start the same initial conditions.
However, for the purpose of highlighting the effects of radiation reaction, we overlay the trajectories of electrons evolving radiation reaction-free (blue lines) with trajectories of radiating electrons (orange lines).
As the electrons lose their momentum to radiation emission, a feature of their motion that is common to both examples is that their Larmor radii will gradually decrease, while their cyclotron frequencies increase.
This conveniently makes the guiding center trajectory a better approximation of the full-orbit motion over time by further separating the gyration scales from the scales governing the variation of the fields.
In Figure \ref{fig:drifts}.$(a2)$ and \ref{fig:drifts}.$(b2)$, we show their drifting motion, where we have also plotted the predicted value for the magnitude of the 'classical' drift velocity when $\omega_R \rightarrow 0$.
From Figure \ref{fig:drifts}, it is clear that the $\boldsymbol{E} \times \boldsymbol{B}$ drift remains unchanged with radiation reaction, as expected, while the gradient drift slows down, significantly deviating from its classical counterpart.

Generally, all first-order particle drifts should decay in the radiation reaction-dominated regime, since they always depend on the particle's momentum.
On the one hand, some drift velocities arise from the gyro-motion of the particle, i.e., as the particle gyrates, it experiences regions of alternating field strength that cause the length of its gyro-radius to oscillate, resulting in a non-zero net velocity of its guiding center.
This implies that these drifts are a function of the Larmor radius of the particle, $\rho_L \simeq \gamma v_\perp/\omega$, which in turn depends on the momentum component perpendicular to the field lines, $\gamma v_\perp = \gamma |\boldsymbol{v} - v_\parallel \boldsymbol{b_*}|$.
On the other hand, some drift velocities arise from the mean motion of the particle through regions of space where the electromagnetic fields vary in strength or direction, which results in the appearance of 'effective' inertial forces that act on its guiding center and consequently lead to drifts.
These drift velocities should therefore depend either on the inertia of the particle, $\gamma$, and on its parallel momentum, $\gamma v_\parallel$.

There is an important distinction to be made between these two groups of drifts.
Drift velocities belonging to the first group (the gradient drift and $\boldsymbol{v_S}$, which are proportional to $\mu$) will stop completely as $\omega_R t \rightarrow \infty$.
This is a direct consequence of equation \eqref{eq:gc-eom-non-covariant-M}, which guarantees that the magnetic moment of the particle, and therefore its Larmor radius, tend to zero as the particle radiates.
Conversely, drift velocities belonging to the second group (the polarization and curvature drifts) do not stop completely, even as $\omega_R t \rightarrow \infty$.
As $\mu \rightarrow 0$, the particle enters a regime where it stops losing longitudinal momentum (notice how, in equation \eqref{eq:radiation-reaction-terms}, $[d(\gamma v_\parallel)/dt]_R \rightarrow 0$ when $\mu \rightarrow 0$), and therefore these drifts asymptotically decay to a non-zero value.

\subsection{Particle motion in a magnetic mirror in the radiative regime}

We now use our results to examine the magnetic mirror, a configuration pervasive in several physical scenarios.
Equation \eqref{eq:gc-eom-non-covariant-U} describes the time evolution of the particle's longitudinal momentum.
The zeroth-order motion is described by the first term on the right-hand side of equation \eqref{eq:gc-eom-non-covariant-U}, corresponding to the electric field acceleration, while all remaining terms are accelerations due to either field inhomogeneities or radiative losses.
For a magnetic mirror configuration, we focus on the term
\begin{equation}\label{eq:mirroring-force}
\bigg[ \frac{d ( \gamma v_\parallel )}{dt} \bigg]_M = - \frac{\mu}{\gamma m} \Big( \boldsymbol{b_*} \cdot \frac{\partial \mathcal{B}}{\partial \boldsymbol{x}} \Big) ,
\end{equation}
which corresponds to a mirroring acceleration, responsible for particle reflection whenever they experience an increasing gradient of the magnetic field.
This has been exploited to construct magnetic confinement devices \citep{Endrizzi-2023,Forest-2024}, and underpins the trapping of charges within magnetic mirrors (e.g., the Van Allen belts).

For each approximately periodic motion a charge performs in a magnetic mirror, there is a corresponding adiabatic invariant associated with the action integral $J_i = \oint p_i \, dq_i$, where $q_i$ and $p_i$ are generalized canonical coordinates and momenta linked to that motion \citep{Northrop-1963,Jackson-1999}.
The magnetic moment, $\mu \simeq m \gamma^2 v_\perp \vphantom{}^{\!\!2}/(2\mathcal{B})$, is considered the first adiabatic invariant, and is proportional to the action integral over the gyro-motion of the particle.
In addition, a particle confined in a magnetic mirror also bounces along the direction of the field lines, due to the mirroring acceleration in Eq.\,\eqref{eq:mirroring-force}, and experiences a slow precession of its guiding center around the symmetry axis of the mirror, due to drift velocities.
This in turn results in two more invariants,
\begin{equation}\label{eq:adiabatic-invariants}
J \equiv \oint \gamma m v_\parallel \boldsymbol{b_*} \cdot d\boldsymbol{l} \quad \mathrm{and} \quad \Phi \equiv \oint \gamma m \boldsymbol{v_\phi} \cdot d\boldsymbol{l} + \frac{q}{c} \Psi ,
\end{equation}
where $d\boldsymbol{l}$ is the path element linked to the respective periodic motion of each adiabatic invariant, $\boldsymbol{v_\phi}$ is the azimuthal drift velocity around the symmetry axis of the mirror, and $\Psi = \oint \boldsymbol{A_\phi} \cdot d\boldsymbol{l}$ is the magnetic flux enclosed by the drifting motion of the particle around this axis.
In \citet{Wierzchucka-2026}, it is shown that the adiabatic invariance of the quantity $J_i = \oint p_i \, dq_i$ can also be interpreted as a conservation law for the phasespace area delimited by its corresponding periodic motion in the $\{q_i,p_i\}$-subspace: 
$\mu$ is preserved when the phasespace area perpendicular to the magnetic field is conserved (Eq.\,$(2.34)$ in \citet{Wierzchucka-2026}); while $J$ is preserved when the phasespace area along the magnetic field is conserved (Eq.\,$(2.49)$ in \citet{Wierzchucka-2026}).
Since radiation reaction is known to compress phasespace volume \citep{Bilbao-2024}, it is expected that its inclusion in guiding center theory will break the invariance of $\mu$ and $J$.

In fact, over timescales where a charge loses a non-negligible fraction of its kinetic energy, $\mu$ decays at a rate predicted by equation \eqref{eq:gc-eom-non-covariant-M}, and ceases to be a constant of motion.
This in turn weakens the mirroring effect (notice how, in Eq.\,\eqref{eq:mirroring-force}, the mirroring acceleration is proportional to $\mu$), meaning that the bouncing motion of a particle in a magnetic mirror is therefore not periodic, and $J$ will also not be conserved.
Conversely, the effect of radiation reaction on $\Phi$ can be neglected when the magnetic flux term dominates in equation \eqref{eq:adiabatic-invariants}, i.e., when $\Phi \simeq (q/c) \Psi$.
As discussed in the previous subsection, while radiation reaction will gradually slow down particle drifts (meaning that the contour integral involving $\boldsymbol{v_\phi}$ in Eq.\,\eqref{eq:adiabatic-invariants} decays as a particle radiates), it does not introduce new ones, and so the precession motion of a particle around the mirror axis will remain confined to a stable and closed trajectory.
The magnetic flux enclosed by this trajectory, $\Psi$, and in turn the third adiabatic invariant, $\Phi$, are therefore constants of motion to first-order in $\epsilon$, even in the radiation-reaction dominated regime.

\begin{figure}
\centering
\includegraphics[width=384pt]{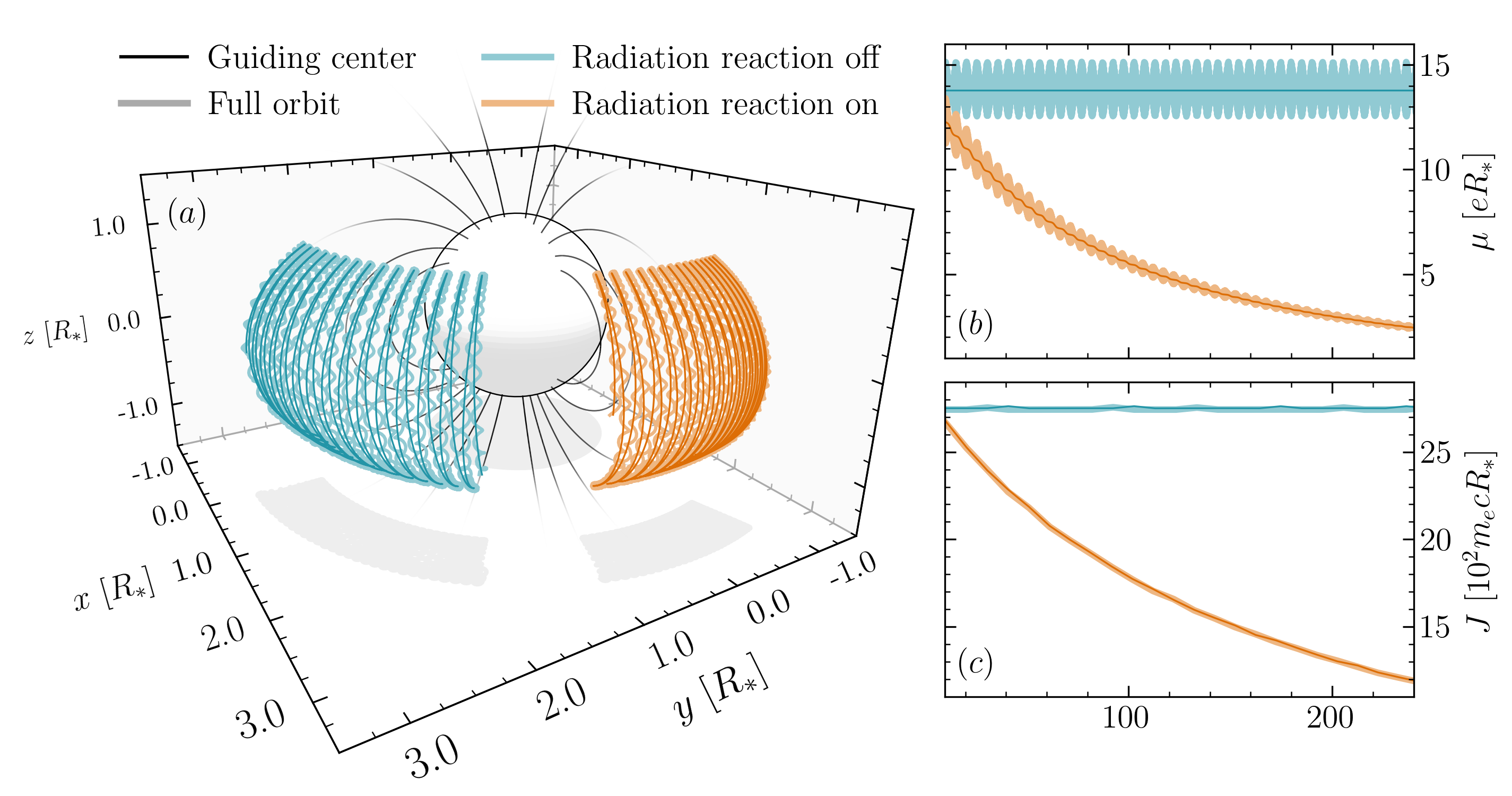}
\caption{
Comparison between the trajectories of electrons in a rotating magnetic dipole.
Radiation losses were neglected when integrating the blue trajectory.
The expression used for the electromagnetic fields is written in Eqs.\,\eqref{eq:dipole}, with $R_* = 1.8 \times 10^1\,\mathrm{cm}$, $\Omega_* = 1.6 \times 10^7\,\mathrm{Hz}$ and $B_* = 9.1 \times 10^7\, \mathrm{G}$.
Note that the parameters used are rescaled in order to provide an example where the different motions of the particle in a dipolar field (i.e., gyration around the magnetic field, reflection along the field lines and precession around the dipole) are clearly visible on its trajectory, in $(a)$.
Both electrons start on the equatorial plane, $\theta_0 = \pi/2$, at a distance $r_0 = 3 R_*$ away from the origin, with energy $\gamma_0 = 1.0 \times 10^3$ and pitch angle $\alpha_0 = \pi/4$.
On $(b)$ and $(c)$, we show the temporal evolution of the first two adiabatic invariants: the magnetic moment $\mu$ and the longitudinal invariant $J$.
With the addition of radiation reaction, these will no longer be preserved and instead decay over time.
After one complete revolution around the dipole, computing the third adiabatic invariant according to Eq.\,\eqref{eq:adiabatic-invariants} yields $|\Phi| \simeq 1.0 \times 10^6 m_e c R_*$ for both the non-radiating and radiating electrons, with a relative difference less than $0.1\%$.
Thus, $\Phi$ is still preserved in the radiation reaction-dominated regime.
}
\label{fig:dipole}
\end{figure}

In Figure \ref{fig:dipole}, we illustrate this argument by following two electrons in a rotating magnetic dipole with radius $R_*$ and rotational frequency $\Omega_*$.
The electromagnetic fields are written in spherical coordinates, $\boldsymbol{r} = ( r,\phi,\theta )$, as
\begin{subequations}\label{eq:dipole}
\begin{align}
\begin{split}
&\boldsymbol{E}(\boldsymbol{r}) = \frac{R_* \Omega_*}{c}\frac{B_*}{2} \Big( \frac{R_*}{r} \Big)^{\!4} \big[ ( 1 - 3\,\mathrm{cos}^2 \theta ) \boldsymbol{e}_r - ( 2\,\mathrm{sin}\,\theta\,\mathrm{cos}\,\theta ) \boldsymbol{e}_\theta \big] ,
\end{split}
\\
\begin{split}
&\boldsymbol{B}(\boldsymbol{r}) = \frac{B_*}{2} \Big( \frac{R_*}{r} \Big)^{\!3} \big[ ( 2\,\mathrm{cos}\,\theta ) \boldsymbol{e}_r + ( \mathrm{sin}\,\theta ) \boldsymbol{e}_\theta \big] ,
\end{split}
\end{align}
\end{subequations}
where $B_*$ is the maximum field strength at the dipole's surface.
In Figure \ref{fig:dipole}.$(b)$ and \ref{fig:dipole}.$(c)$, we show the temporal evolution of the first two adiabatic invariants, $\mu$ and $J$, which confirms that both quantities decay for the radiating electron (orange lines), and are thus not adiabatic invariants in the radiation reaction-dominated regime.
In Figure \ref{fig:dipole}.$(a)$, we compare the trajectories of the non-radiating electron with the radiating electron's, from which we can infer that the drift velocity around the dipole slows down for the latter.
Even so, computing $\Phi$ after one full revolution around the dipole confirms that it is preserved to $\mathit{O}(\epsilon)$, whether or not radiative losses are taken into account.

Lastly, we illustrate how particle trapping in magnetic confinement devices is affected in the radiation reaction-dominated regime.
In \citet{Forest-2024}, the feasibility of high-field axisymmetric mirrors is considered.
This can improve the confinement of fusion plasmas, although it introduces new challenges that may harm performance, e.g., synchrotron losses and the decrease of the overall confinement time.
In the non-radiative regime, a particle is expected to remain trapped indefinitely in the absence of external factors (such as collisions or plasma instabilities) as long as it does not fall into the loss cone, i.e., the region of momentum space defined by the condition $\tan^2 \alpha_0 < 1/( R_M - 1 )$, where $\alpha_0 \equiv \arctan |v_{\perp 0}/v_{\parallel 0}|$ is the pitch angle of the particle at the midplane of the mirror, and $R_M$ the mirror ratio \citep{Jackson-1999}.
Combining equations \eqref{eq:radiation-reaction-terms} and \eqref{eq:mirroring-force}, the differential equation for the pitch angle of a particle in a magnetic mirror is
\begin{equation}\label{eq:pitch-angle}
\frac{1}{\tan \alpha} \frac{d \tan \alpha}{d t} = v_\parallel \boldsymbol{b_*} \cdot \Big( \frac{1}{\mathcal{B}} \frac{\partial \mathcal{B}}{\partial \boldsymbol{x}} \Big) - \frac{\omega_R}{\gamma} .
\end{equation}
Equation \eqref{eq:pitch-angle} implies that radiative losses (second term on the right-hand side) tend to align the velocity of a particle with the local direction of the field lines, which would eventually lead to the violation of the trapping condition and its subsequent escape from the mirror.
For relativistic particles, $\gamma \gg 1$ this effect is negligible and radiation reaction mainly acts as a drag against the particles' total momentum (synchrotron-cooling regime).
Conversely, non-relativistic particles mainly lose perpendicular momentum as they radiate (cyclotron-cooling regime).
This suggests that detrapping mostly occurs in the non-relativistic regime.

We can estimate the confinement time of a radiating charge in a magnetic mirror.
For this purpose, we consider the simplified model of a test particle in a static magnetic field, written in cylindrical coordinates, $\boldsymbol{r} = (\rho,\phi,z)$, as
\begin{equation}\label{eq:mirror}
\boldsymbol{B}(\boldsymbol{r}) = B_0 \big[ ( - \rho z/\lambda^2 ) \boldsymbol{e}_\rho + ( 1 + z^2/\lambda^2 ) \boldsymbol{e}_z \big] ,
\end{equation}
where $B_0$ is the field strength at the midplane of the mirror and $\lambda$ is a characteristic length for the variation of the magnetic field.
We consider no background electric field.
In this scenario, equations \eqref{eq:gc-eom-non-covariant} reduce to
\begin{subequations}\label{eq:bounce_equations}
\begin{align}
\begin{split}\label{eq:bounce_equations_X}
&\frac{d^2 z}{d \tau^2} = - \omega_{M0}\vphantom{}^{\!2} \frac{\mu}{\mu_0} z - \omega_{R0} \Big[ u_{\perp 0}\vphantom{}^{\!2} ( 1 + z^2/\lambda^2 )^3 \frac{\mu}{\mu_0} \Big] \frac{d z}{d \tau} ,
\end{split}
\\
\begin{split}\label{eq:bounce_equations_M}
&\frac{1}{\mu} \frac{d \mu}{d \tau} = - 2 \omega_{R0} \Big[ u_{\perp 0}\vphantom{}^{\!2} ( 1 + z^2/\lambda^2 )^3 \frac{\mu}{\mu_0} + ( 1 + z^2/\lambda^2 )^2 \Big],
\end{split}
\\
\begin{split}\label{eq:bounce_equations_G}
&\frac{1}{\gamma}\frac{d \gamma}{d \tau} = - \omega_{R0} \Big[ u_{\perp 0}\vphantom{}^{\!2} ( 1 + z^2/\lambda^2 )^3 \frac{\mu}{\mu_0} \Big ] .
\end{split}
\end{align}
\end{subequations}
We define the following constants:
$\omega_{M0} \equiv u_{\perp 0}\vphantom{}(c/\lambda)$ is the characteristic frequency for the bouncing motion of the charge along the field lines, while $\omega_{R0} \equiv 2 q^4 B_0\vphantom{}^{\!2}/(3 m^3 c^5)$ is the characteristic frequency for radiation damping at the midplane of the mirror; and $u_{\perp 0}\vphantom{}^{\!2} \equiv 2 B_0 \mu_0 / (m c^2)$ is the initial proper velocity of the particle perpendicular to the magnetic field.
For the sake of simplicity, we assume that the particle starts at the midplane, $z(\tau_0) = 0$, with a known initial energy, $\gamma_0$, and magnetic moment, $\mu_0$.

Equations \eqref{eq:bounce_equations} make up a system of nonlinear coupled differential equations, with no analytical solution.
In order to get an approximate expression for the change in energy and magnetic moment after each reflection, we can integrate Eqs.\,\eqref{eq:bounce_equations_M} and \eqref{eq:bounce_equations_G} over the radiation reaction-free trajectory.
This approach requires radiation reaction to be a much smaller contribution to particle motion than the mirroring effect, suggesting that $\omega_{R0}/\omega_{M0} \ll 1$ and acts as a smallness parameter.
We can thus solve Eqs.\,\eqref{eq:bounce_equations} perturbatively in this regime.
The radiation reaction-free trajectory is then described by equations \eqref{eq:bounce_equations} in the limit where $\omega_{R0} \rightarrow 0$, and yields a simple harmonic motion along the field lines, $z^{(0)}(\tau) = (\lambda/\tan \alpha_0) \sin ( \omega_{M 0} \tau )$.
After bouncing of a mirror, the particle returns to its starting position, $z^{(0)}(\tau_0 + \pi/\omega_{M0}) = 0$, and loses a small fraction of its energy and magnetic moment, $\Delta \gamma$ and $\Delta \mu$, respectively, which we can get an estimate for (accurate to first-order in $\omega_{R0}/\omega_{M0}$) when integrating Eqs.\,\eqref{eq:bounce_equations_M} and \eqref{eq:bounce_equations_G} over the radiation reaction-free trajectory:
\begin{subequations}\label{eq:bounce_loss}
\begin{align}
\begin{split}
\frac{\Delta \gamma}{\gamma_0} = - \pi \frac{\omega_{R0}}{\omega_{M0}} \bigg[ u_{\perp 0}\vphantom{}^{\!2} \bigg( 1 + \frac{3}{2} \frac{1}{\tan^2 \alpha_0} + \frac{9}{8} \frac{1}{\tan^4 \alpha_0} + \frac{5}{16} \frac{1}{\tan^6 \alpha_0} \bigg) \bigg] ,
\end{split}
\\
\begin{split}
\frac{\Delta \mu}{\mu_0} = - 2 \pi \frac{\omega_{R0}}{\omega_{M0}} \bigg( 1 + \frac{1}{\tan^2 \alpha_0} + \frac{3}{8} \frac{1}{\tan^4 \alpha_0} \bigg) + 2 \frac{\Delta \gamma}{\gamma_0} .
\end{split}
\end{align}
\end{subequations}

We can use equations \eqref{eq:bounce_loss} to define a map between consecutive crossings of the midplane, describing the trajectory of a particle in momentum space at discrete proper time steps, i.e., $\gamma(\tau_0+\pi/\omega_{M0}) = \gamma_0 + \Delta \gamma$ and $\mu(\tau_0+\pi/\omega_{M0}) = \mu_0 + \Delta \mu$.
Denoting respectively by $\gamma_n$ and $\mu_n$ the energy and magnetic moment at the $n$-th crossing (with $n = 0$ corresponding to the initial conditions), we define
\begin{equation}\label{eq:nth-quantities}
u_{\perp n} \vphantom{}^{\!2} \equiv \frac{2 B_0 \mu_n}{m c^2} , \quad \omega_{Mn} \equiv \frac{c u_{\perp n}}{\lambda} \quad \mathrm{and} \quad \tan^2 \alpha_n = \frac{u_{\perp n}\vphantom{}^{\!2}}{\gamma_n\vphantom{}^{\,2} - u_{\perp n}\vphantom{}^{\!2} - 1} ,
\end{equation}
where the last relation follows from the on-shell condition, Eq.\,\eqref{eq:lorentz-factor-first-order}.
Unlike the quantities in equation \eqref{eq:nth-quantities}, which must be evaluated with the state of the particle at the beginning of each reflection, $\omega_{R0}$ is set by the midplane field and is constant for every reflection.
The map then reads
\begin{subequations}\label{eq:map}
\begin{align}
\begin{split}
\gamma_{n+1} = \gamma_n &\bigg[ 1 - \pi \frac{\omega_{R0}}{\omega_{Mn}} u_{\perp n} \vphantom{}^{\!2} P \big( 1/\tan^2 \alpha_n \big) \bigg],
\end{split}
\\
\begin{split}
\mu_{n+1} = \mu_n &\bigg[ 1 - 2 \pi \frac{\omega_{R0}}{\omega_{Mn}} \Big( Q \big( 1/\tan^2 \alpha_n \big) + u_{\perp n} \vphantom{}^{\!2} P \big( 1/\tan^2 \alpha_n \big) \Big) \bigg] ,
\end{split}
\end{align}
\end{subequations}
with $P (x) = 1 + (3/2)x + (9/8)x^2 + (5/16)x^3$ and $Q (x) = 1 + x + (3/8)x^2$, and is therefore only valid while $\gamma_{n+1}/\gamma_n - 1 \ll 1$ and $\mu_{n+1}/\mu_n - 1 \ll 1$.
The particle remains confined within the mirror while its pitch angle stays outside the loss cone, meaning that the number of reflections before it escapes is given by
\begin{equation}
N = \min \Big\{ n \ge 0 : \tan^2 \alpha_n < 1/(R_M - 1) \Big\} .
\end{equation}
For $0 \le n < N$, the duration of the $n$-th reflection is given by $\Delta \tau_n = \pi/\omega_n$ in proper time, and $\Delta t_n = \gamma_n \Delta \tau_n$ in laboratory time.
After $N$ reflections, the particle enters the loss cone and thus escapes after a duration of $\Delta t_N = (\gamma_N/\omega_N) \arcsin ( \sqrt{R_M - 1} \tan \alpha_N )$.
The confinement time of a radiating particle, $t_\mathrm{esc}$, is then defined as the sum of all time segments up until the particle enters the loss cone, plus the time needed to escape,
\begin{equation}\label{eq:confinement_time}
t_\mathrm{esc} \equiv \pi \sum_{n=0}^{N-1}  \frac{\gamma_n}{\omega_{Mn}} + \frac{\gamma_N}{\omega_{MN}} \arcsin \Big( \sqrt{R_M - 1} \tan \alpha_N \Big) ,
\end{equation}

\begin{figure}
\centering
\includegraphics[width=384pt]{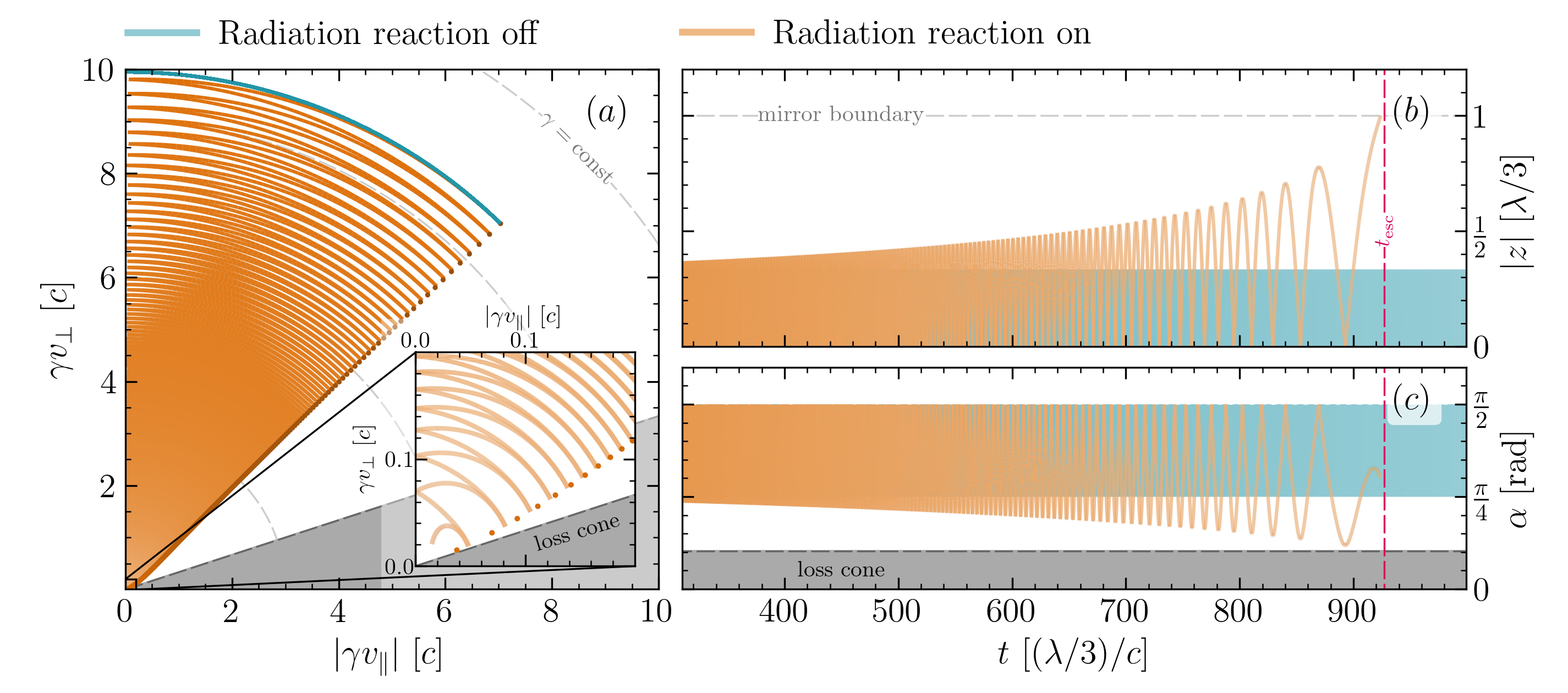}
\caption{
Comparison between the trajectories of electrons in a magnetic mirror.
Radiative losses were neglected when integrating the blue trajectory.
The expression used for the magnetic field is written in Eq.\,\eqref{eq:mirror}, with $B_0 = 9.1 \times 10^9 \, \mathrm{G}$ and $\lambda = 6.2 \times 10^{-5} \mathrm{cm}$.
Both electrons start at the midplane of the mirror, $z_0 = 0$, with energy $\gamma_0 = 1.0 \times 10^1$ and pitch angle $\alpha_0 = \pi/4$.
When an electron reaches $|z| = \lambda/3$, which corresponds to a mirror ratio of $R_M = 10$, we consider it to have escaped from the mirror.
After being reflected, the radiating electron returns to the midplane with less momentum than it started with, which can be seen in $(a)$.
The estimates for the parallel and perpendicular momentum after each bounce, obtained from Eqs.\,\eqref{eq:map}, are marked over the full momentum space trajectory (dark orange dots).
Moreover, the pitch angle of the radiating electron at the midplane of the mirror will also decrease over time, as seen in plot $(c)$, and the electron eventually falls into the loss cone, leading to its subsequent escape.
In plot $(b)$, we show a direct comparison between the bouncing motion of the two electrons along the symmetry axis of the mirror, where we marked an estimate for the confinement time, $t_\mathrm{esc}$ in Eq.\,\eqref{eq:confinement_time}, with a red dashed line.
The relative error between the estimate and the actual time the electron escapes (retrieved from the numerical simulation) is around $0.3\%$.
}
\label{fig:mirror}
\end{figure}

In Figure \ref{fig:mirror}, we consider a simulation of two electrons confined in a high-field axisymmetric mirror, with the same simplified background field as in equation \eqref{eq:mirror}.
The initial conditions for both electrons are the same and were chosen such that they were initially trapped.
Similarly to the previous cases, we compare a radiation reaction-free trajectory (blue lines) with the trajectory of a radiating electron (orange lines).
Figure \ref{fig:mirror}.$(a)$ depicts both trajectories in momentum space.
The trajectory of the non-radiating electron stays confined in the circumference given by $(\gamma v_\parallel)^2 + (\gamma v_\perp)^2 = \gamma_0 \vphantom{}^{\!2} - 1$ due to energy conservation, while the 'radius' for the trajectory of the radiating electron (orange line) shrinks as it loses energy.
The parallel and perpendicular momentum at each midplane crossing, obtained from Eqs.\,\eqref{eq:map}, are marked with dark orange dots, and match well with the true trajectory of the radiating electron.
Figures \ref{fig:mirror}.$(b)$ and \ref{fig:mirror}.$(c)$ respectively show the bouncing motion along the mirror axis and the pitch angle as functions of time.
We note that these two quantities are correlated:
as the electron returns to the midplane being reflected, its pitch angle will be slightly smaller than what it started with, which in turn allows the electron to reach regions of stronger magnetic field on the next bounce (we recall that the amplitude of the trajectory is $\lambda/\tan \alpha_n$).
This consequently leads to stronger cooling and thus faster decay of the pitch angle, forming a closed feedback loop until the electron falls into the loss cone and escapes.
Our estimate for the confinement time, Eq.\,\eqref{eq:confinement_time}, is marked with a red dashed line in Figures \ref{fig:mirror}.$(b)$ and \ref{fig:mirror}.$(c)$, and slightly overestimates the true confinement time with negligible error.
We note that this example was rescaled in order to allow for a better view of the radiating electron's trajectory.
Even so, our estimates match well with simulations, which suggests they should apply in realistic regimes closer to the ones found in laboratory confinement devices, where synchrotron losses are expected to be even weaker, and thus $\omega_{R0}/\omega_{M0}$ even smaller \citep{Endrizzi-2023,Forest-2024}.

In the non-relativistic regime, we can obtain a closed-form expression for the confinement time.
Combining Eqs.\,\eqref{eq:map} and only keeping first order terms in $\omega_{R0}/\omega_{M0}$, a map for the pitch angle can be constructed and written as
\begin{equation}\label{eq:map_pitch}
\tan^2 \alpha_{n+1} = \tan^2 \alpha_n \bigg[ 1 - \pi \frac{\omega_{R0}}{\omega_{Mn}} \bigg( 1 + \frac{1}{2} \frac{1}{\tan^2 \alpha_n} + \frac{1}{8} \frac{1}{\tan^4 \alpha_n} \bigg) \bigg] .
\end{equation}
We now make the following assumption: in the limit where $\omega_{R0} \Delta \tau_n \rightarrow 0$, we can treat Eq.\,\eqref{eq:map_pitch} as if it were the discrete approximation of a continuous differential equation for the midplane pitch angle, i.e., $( \tan^2 \alpha_{n+1} - \tan^2 \alpha_n ) / \Delta \tau_n \simeq d( \tan^2 \alpha )/ d \tau$.
This allows us to derive the following differential equation:
\begin{equation}\label{eq:pitch_continuous}
\frac{1}{\tan^2 \alpha}\frac{d \tan^2 \alpha}{d \tau} = - \omega_{R0} \bigg( 1 + \frac{1}{2} \frac{1}{\tan^2 \alpha} + \frac{1}{8} \frac{1}{\tan^4 \alpha} \bigg) ,
\end{equation}
which is independent of the particle's energy and magnetic moment.
In addition, equation \eqref{eq:pitch_continuous} is separable and integrable.
The proper confinement time is then defined as the instant when the particle crosses into the loss cone, $\tan^2 \alpha = 1/(R_M - 1)$, yielding 
\begin{equation}\label{eq:proper_time_escape}
\tau_\mathrm{esc} \equiv \frac{1}{\omega_{R0}} \Big( G \big( R_M - 1 \big) - G \big( 1/\tan^2 \alpha_0 \big) \Big) ,
\end{equation}
where $G( x ) = \ln x - \ln ( x^2 + 4x + 8 )/2 - \arctan ( 1 + x/2 )$.
Although equation \eqref{eq:proper_time_escape} is generally applicable for arbitrary energies, we note that if the particle is non-relativistic, $\gamma \simeq 1$, its proper time will closely match the laboratory time, and so we have that $\tau_\mathrm{esc} \simeq t_\mathrm{esc}$ is a good approximation for its confinement time.

\section{Conclusion}
\label{sec:IV}

In this work, we have derived the covariant equations of motion for the guiding center of a particle in non-uniform fields, which factors in the leading-order contribution of the classical radiation reaction force according to the Landau-Lifshitz model.
These equations are valid to first-order in $\epsilon \simeq \rho_L|\frac{1}{B}\frac{\partial B}{\partial \boldsymbol{x}}|$, and were numerically verified to be accurate when compared against full-orbit test particle simulations.
Our results extend previous works \citep{Vandervoort-1960,Northrop-1963} and, aside from requiring the slowly-varying fields condition and the classical regime of radiation reaction, do not enforce any further assumptions about the nature of the electromagnetic field and particle momentum.

Our results have shown that the inclusion of radiation reaction in guiding center theory does not introduce new particle drifts to first-order in $\epsilon$ in the guiding center equations, but rather it appears as dissipative terms that lead to the decay of already existing drifts.
The only exception is the $\boldsymbol{E} \times \boldsymbol{B}$ drift, since it is the only drift velocity that does not depend on particle momentum.
The magnetic moment of a particle is no longer an adiabatic invariant of motion in the radiative regime, and decays as the particle loses momentum through radiation emission.
Consequently, the bouncing motion of a particle in a magnetic mirror is also no longer periodic because the mirroring force now weakens over time, which also breaks the adiabatic invariance of the longitudinal invariant.
Conversely, the third adiabatic invariant is preserved to $\mathit{O}(\epsilon)$, even in the radiation reaction-dominated regime.
Lastly, radiating particles were shown to escape magnetic mirrors after a finite time, even if initially fulfilling the trapping condition.
We provide bounce-averaged estimates for the change in energy and magnetic moment, which can in turn be used to compute an approximate value for the confinement time of a radiating particle.
Our results are applicable to realistic laboratory settings, and the evaluation of the importance of synchrotron losses in the WHAM or BEAM experiments could be addressed in a future work \citep{Endrizzi-2023,Bacchini-2020}.

Here, we aim to describe and summarize the effects of radiation reaction on the different single particle dynamics.
Our model is also well-suited for the study of relativistic particle dynamics in strongly magnetized systems, and so could be used to investigate collisionless plasma magnetospheres of compact objects where radiative losses are expected to come into play \citep{Bacchini-2020,Torres-2024}.

\section*{Acknowledgments}

This work was partially supported by the Foundation for Science and Technology, I.P. (FCT) through the project X-Maser (No. 2022.02230.PTDC).
Simulations were performed at MareNostrum 5 (Barcelona Supercomputing Center, Spain), funded by the FCT project No. 2025.09396.CPCA.A3.
IPFN’s activities were supported by FCT through the project UID/50010/2025 (https://doi.org/10.54499/UID/50010/2025).

\appendix

\section{Net four-force due to field inhomogeneities}
\label{sec:AI}

The term within angled brackets in equation \eqref{eq:landau-lifshitz-averaged} is to be averaged over multiple gyro-periods fulfilling the slowly-varying fields condition, in Eqs.\,\eqref{eq:slowly-varying-fields-condition},
\begin{equation}\label{eq:ai-i}
\frac{q}{m c} \big\langle x_\mathcal{B} \vphantom{}^{\!(0)\eta} \partial_\eta F^\mu_{\ \nu} u_\mathcal{B} \vphantom{}^{\!(0)\nu} \big\rangle = \frac{q}{m c} \frac{\omega}{2 \pi} \int_{-\frac{\pi}{\omega}}^{+\frac{\pi}{\omega}} x_\mathcal{B} \vphantom{}^{\!(0)\eta} \partial_\eta F^\mu_{\ \nu} u_\mathcal{B} \vphantom{}^{\!(0)\nu} d\tau ,
\end{equation}
where all quantities are defined in the main text.
The expressions for  $u_\mathcal{B} \vphantom{}^{\!(0)\mu}$ and $x_\mathcal{B} \vphantom{}^{\!(0)\mu}$ are outlined in equations \eqref{eq:four-velocity-solution} and \eqref{eq:four-position-solution}, and can be substituted directly into \eqref{eq:ai-i}. 
The field derivatives, $\partial_\eta F^\mu \vphantom{}_{\!\nu}$, are effectively constant within the proper time intervals we are averaging over and can therefore be taken out of the integral.
Moreover, as addressed in section \ref{sec:II}, the energy lost to radiation reaction is negligible in proper time intervals fulfilling equation \eqref{eq:last-condition}.
Within those intervals, the denominators of $u_\mathcal{B} \vphantom{}^{\!(0)\mu}$ and $x_\mathcal{B} \vphantom{}^{\!(0)\mu}$ are approximately constant, and can also be taken out of the integral.
From there, the integration of \eqref{eq:ai-i} is direct, as it only involves simple trigonometric functions, and yields
\begin{equation}\label{eq:ai-ii}
\frac{q}{m c} \big\langle x_\mathcal{B} \vphantom{}^{\!(0)\eta} \partial_\eta F^\mu_{\ \nu} u_\mathcal{B} \vphantom{}^{\!(0)\nu} \big\rangle = \frac{c}{2\mathcal{B}} \underbrace{\frac{-1}{| u_{\mathcal{B}0}^{\ \ \sigma} |^2 + | u_{\mathcal{E}0}^{\ \ \sigma} |^2 \, \mathrm{e}^{2 \omega_R \tau}}}_{= | u_\mathcal{B} \vphantom{}^{\!(0)\sigma} |^2/| u_{\mathcal{B}0} \vphantom{}^{\!\sigma} |^2} \partial_\eta F^\mu_{\ \nu} \big( u_{\mathcal{B}0}^{\ \ \eta} v_{\mathcal{B}0}^{\ \ \nu} - v_{\mathcal{B}0}^{\ \ \eta} u_{\mathcal{B}0}^{\ \ \nu} \big) .
\end{equation}

The underlined factor of equation \eqref{eq:ai-ii} can be written in differential form, since it is proportional to $|u_\mathcal{B} \vphantom{}^{\!(0)\nu}|\vphantom{}^2 = g_{\mu\nu} u_\mathcal{B} \vphantom{}^{\!(0)\mu} u_\mathcal{B} \vphantom{}^{\!(0)\nu}$.
    As such, the differential equation describing its evolution can be directly obtained by multiplying equation \eqref{eq:landau-lifshitz-reduced-decoupled-magnetic} with $2 g_{\mu\nu} u_\mathcal{B} \vphantom{}^{\!(0)\nu}$.
Provided that the fields vary adiabatically, implying that $d \mathcal{B}/d\tau \sim \mathit{O} (\epsilon)$, we can then employ the relation $|u_\mathcal{B} \vphantom{}^{\!(0)\nu}|\vphantom{}^2 \equiv 2\mathcal{B}\mu/(mc^2)$ in order to obtain the zeroth-order differential equation describing the temporal evolution of $\mu$ in the radiative regime:
\begin{equation}\label{eq:ai-iii}
\frac{d \mu}{d \tau} = - 2 \omega_R \Big( 1 + \frac{2 \mathcal{B} \mu}{m c^2} \Big) \mu .
\end{equation}

Returning to equation \eqref{eq:ai-ii}, we employ the homogeneous Maxwell's equations (written in covariant form as $\partial_\eta F_{\mu\nu} + \partial_\mu F_{\nu\eta} + \partial_\nu F_{\eta\mu} = 0$), in order to write it as
\begin{equation}\label{eq:ai-iv}
\frac{q}{m c} \big\langle x_\mathcal{B} \vphantom{}^{\!(0)\eta} \partial_\eta F^\mu_{\ \nu} u_\mathcal{B} \vphantom{}^{\!(0)\nu} \big\rangle = \frac{\mu}{m c} \frac{-1}{| u_{\mathcal{B}0} \vphantom{}^{\!\sigma} |^2} \big( \partial^\mu F_{\nu\eta} v_{\mathcal{B}0}^{\ \ \nu} u_{\mathcal{B}0}^{\ \ \eta} \big) .
\end{equation}
The term within round brackets of equation \eqref{eq:ai-iv} can then be rewritten via the product rule, i.e., $\partial^\mu F_{\nu\eta} v_{\mathcal{B}0}\vphantom{}^{\!\nu} u_{\mathcal{B}0}\vphantom{}^{\!\eta} = \partial^\mu (F_{\nu\eta} u_{\mathcal{B}0}\vphantom{}^{\!\eta}) v_{\mathcal{B}0}\vphantom{}^{\!\nu} - \partial^\mu u_{\mathcal{B}0}\vphantom{}^{\!\eta} F_{\nu\eta} v_{\mathcal{B}0}\vphantom{}^{\!\nu}$, which in turn is further simplified into $\partial^\mu F_{\nu\eta} v_{\mathcal{B}0}\vphantom{}^{\!\nu} u_{\mathcal{B}0}\vphantom{}^{\!\eta} = (|v_{\mathcal{B}0}\vphantom{}^{\!\nu}|\vphantom{}^2) \partial^\mu \mathcal{B} - (\mathcal{B}/2)\partial^\mu |v_{\mathcal{B}0}\vphantom{}^{\!\nu}|\vphantom{}^2 + (\mathcal{B}/2)\partial^\mu |u_{\mathcal{B}0}\vphantom{}^{\!\nu}|\vphantom{}^2$ when we apply the properties of the special subspaces of the field tensor, in Eq.\,\eqref{eq:eigenvector-properties}.
Lastly, it can also be easily inferred from the definition of $v_{\mathcal{B}0} \vphantom{}^{\mu}$ that $| v_{\mathcal{B}0} \vphantom{}^{\!\nu} |^2 = | u_{\mathcal{B}0} \vphantom{}^{\!\nu} |^2$, which finally allows us to write equation \eqref{eq:ai-iv} as
\begin{equation}\label{eq:ai-v}
\frac{q}{m c} \big\langle x_\mathcal{B} \vphantom{}^{\!(0)\eta} \partial_\eta F^\mu_{\ \nu} u_\mathcal{B} \vphantom{}^{\!(0)\nu} \big\rangle = - \frac{\mu}{m c} \partial^\mu \mathcal{B} .
\end{equation}

\section{Non-manifestly covariant guiding center equations}
\label{sec:AII}

First, we establish some useful relations regarding the eigenvectors of $F^\mu\vphantom{}_{\!\nu}$.
Recalling the properties written in equation \eqref{eq:eigenvector-properties}, any four-vector $A_\mathcal{E}\vphantom{}^{\mu} = (A_\mathcal{E}\vphantom{}^{\!0},A_\mathcal{E}\vphantom{}^{\!i})$ belonging to the $\pm \mathcal{E}$-subspace of $F^\mu\vphantom{}_{\!\nu}$, obeys the following equations:
\begin{subequations}\label{eq:aii-i}
\begin{align}
\begin{split}\label{eq:aii-ia}
&\big( A_\mathcal{E}^{\ 0} \boldsymbol{E} + \boldsymbol{A_\mathcal{E}} \times \boldsymbol{B} \big) \cdot \boldsymbol{E} = \mathcal{E}^2 A_\mathcal{E}^{\ 0} ,
\end{split}
\\
\begin{split}\label{eq:aii-ib}
&\big( \boldsymbol{A_\mathcal{E}} \cdot \boldsymbol{E} \big) \boldsymbol{E} + \big( A_\mathcal{E}^{\ 0} \boldsymbol{E} + \boldsymbol{A_\mathcal{E}} \times \boldsymbol{B} \big) \times \boldsymbol{B} = \mathcal{E}^2 \boldsymbol{A_\mathcal{E}} ,
\end{split}
\end{align}
\end{subequations}
where all quantities are defined in the main text, and we use the bold vector notation, $\boldsymbol{A_\mathcal{E}} \equiv A_\mathcal{E}\vphantom{}^{\!i} \boldsymbol{e}_i$.
For the sake of simplicity, a Cartesian coordinate system is used, although the generalization to arbitrary geometries can be found in \citet{Joaquim-2026-I}.

From equation \eqref{eq:aii-ia}, it is easily inferred that the most general form of the space-like components of $A_\mathcal{E}\vphantom{}^{\mu}$ can be expressed as $\boldsymbol{A_\mathcal{E}} = A_\mathcal{E}\vphantom{}^{\!0} (\boldsymbol{v_E}/c) + A_\parallel \boldsymbol{b_*}$, where $\boldsymbol{v_E}$ is the $\boldsymbol{E} \times \boldsymbol{B}$ drift velocity, as written in the leftmost expression of equation \eqref{eq:ExB}, and with $\boldsymbol{b_*} \cdot \boldsymbol{v_E} = 0$.
We can then retrieve $\boldsymbol{b_*}$ as a function of the fields by applying the general form of $\boldsymbol{A_\mathcal{E}}$ to equation \eqref{eq:aii-ib}, which yields the rightmost expression of equation \eqref{eq:ExB} when we enforce $\boldsymbol{b_*}$ to be of unit length, and also that it reduces to $\boldsymbol{b_*} \rightarrow \boldsymbol{B}/B$ when $\boldsymbol{E} \cdot \boldsymbol{B} \rightarrow 0$.
Analogously, we can obtain a general expression for the space-like components of a four-vector $A_\mathcal{B}\vphantom{}^{\mu} = (A_\mathcal{B}\vphantom{}^{\!0},A_\mathcal{B}\vphantom{}^{\!i})$, belonging to the $\pm \mathrm{i} \mathcal{B}$-subspace of $F^\mu\vphantom{}_{\!\nu}$, by following the same method, which yields $\boldsymbol{A_\mathcal{B}} = A_\mathcal{B}\vphantom{}^{\!0} (c\boldsymbol{v_E}/v_E\vphantom{}^2)+ A_\perp (\boldsymbol{b_*} \times \boldsymbol{v_E}/v_E)$.

Generally, any four-vector $A^\mu = (A^0,A^i)$, such that $A_\mathcal{E}\vphantom{}^\mu = P_{\mathcal{E}}\vphantom{}^{\mu}\vphantom{}_{\!\nu} A^\nu$ and $A_\mathcal{B}\vphantom{}^\mu = P_{\mathcal{B}}\vphantom{}^{\mu}\vphantom{}_{\!\nu} A^\nu$ are its projections onto the special subspaces of $F^\mu\vphantom{}_{\!\nu}$, can therefore be expressed as a sum of both subspace components,
\begin{subequations}\label{eq:aii-ii}
\begin{align}
\begin{split}\label{eq:aii-iia}
&A^0 = A_\mathcal{E}^{\ 0} + A_\mathcal{B}^{\ 0} ,
\end{split}
\\
\begin{split}\label{eq:aii-iib}
&\boldsymbol{A} = \boldsymbol{A_\mathcal{E}} + \boldsymbol{A_\mathcal{B}} = \Big[ A_\mathcal{E}^{\ 0} + A_\mathcal{B}^{\ 0} (c/v_E)^2 \Big] \frac{\boldsymbol{v_E}}{c} + A_\parallel \boldsymbol{b_*} + A_\perp \boldsymbol{b_*} \times \frac{\boldsymbol{v_E}}{v_E} .
\end{split}
\end{align}
\end{subequations}
When written in the form shown in Eq.\,\eqref{eq:aii-iib}, it becomes manifest that $A_\parallel = \boldsymbol{A} \cdot \boldsymbol{b_*}$, $A_\perp = \boldsymbol{A} \cdot( \boldsymbol{b_*} \times \boldsymbol{v_E}/v_E )$, and $\boldsymbol{A} \cdot (\boldsymbol{v_E}/c) = A_\mathcal{E}\vphantom{}^{\!0} (v_E/c)^2 + A_\mathcal{B}\vphantom{}^{\!0}$.
The latter of these expressions can be used together with equation \eqref{eq:aii-iia} to write $A_\mathcal{E}\vphantom{}^{\!0}$ and $A_\mathcal{B}\vphantom{}^{\!0}$ in terms of $A^\mu$,
\begin{equation}\label{eq:aii-iii}
A_\mathcal{E}^{\ 0} = \Gamma_{\!E}\vphantom{}^{\!2} \Big( A^0 - \boldsymbol{A} \cdot \frac{\boldsymbol{v_E}}{c} \Big) \quad \mathrm{and} \quad A_\mathcal{B}^{\ 0} = \Gamma_{\!E}\vphantom{}^{\!2} \Big[ \boldsymbol{A} \cdot \frac{\boldsymbol{v_E}}{c} - A^0 (v_E/c)^2 \Big] .
\end{equation}
We then combine equations \eqref{eq:aii-ii} and \eqref{eq:aii-iii} in order to obtain one last useful relation before deriving the non-manifestly covariant form of the guiding center equations:
\begin{equation}\label{eq:aii-iv}
\big( F^i_{\ \nu} P_{\mathcal{B}\ \sigma}^{\ \nu} A^\sigma \big) \boldsymbol{e}_i = A_\mathcal{B}^{\ 0} \boldsymbol{E} + \boldsymbol{A_\mathcal{B}} \times \boldsymbol{B} = - ( \Gamma_{\!E} \mathcal{B} )  \boldsymbol{b_*} \times \Big[ \boldsymbol{A} - A^0 (\boldsymbol{v_E}/c) \Big] .
\end{equation}

When averaging over the gyro-motion of the particle, its zeroth-order four-velocity reduces to $\langle u^{(0)\mu} \rangle = U_\mathcal{E}\vphantom{}^\mu$.
As such, the gyro-averaged Lorentz factor is given to zeroth-order by $\gamma \simeq U_\mathcal{E}\vphantom{}^{\!0}$.
Because $U_\mathcal{E}\vphantom{}^\mu$ is the projection of the guiding center four-velocity onto the $\pm\mathcal{E}$-subspace of $F^\mu\vphantom{}_{\!\nu}$, its space-like components can be generally expressed as $\boldsymbol{U_\mathcal{E}} = \gamma (\boldsymbol{v_E}/c) + \gamma (v_\parallel/c)$, with $\boldsymbol{U} \cdot \boldsymbol{b_*} = \gamma (v_\parallel/c)$ being the proper velocity of the guiding center along the direction of the field lines, due to Eqs.\,\eqref{eq:aii-ii}.
Using the relation derived in equation \eqref{eq:aii-iv}, we can express the space-like components of $U_\mathcal{B}\vphantom{}^\mu$, in Eq.\,\eqref{eq:gc-eom-covariant-UB}, in the following simplified form:
\begin{equation}\label{eq:aii-v}
\boldsymbol{U_\mathcal{B}} = \frac{\Gamma_{\!E}m}{q\mathcal{B}} \boldsymbol{b_*} \times \bigg( \gamma \frac{d \boldsymbol{v_E}}{d\tau} + \gamma v_\parallel \frac{d \boldsymbol{b_*}}{d\tau} + \frac{\mu}{m} \frac{\partial \mathcal{B}}{\partial \boldsymbol{x}} + \frac{\mu \boldsymbol{v_E}}{m c^2} \frac{\partial \mathcal{B}}{\partial t} \bigg) .
\end{equation}
Combining the definitions of $\boldsymbol{U_\mathcal{E}}$ and $\boldsymbol{U_\mathcal{B}}$ with the relation $\frac{1}{c} \frac{d\boldsymbol{X}}{d\tau} = \boldsymbol{U_\mathcal{E}} + \boldsymbol{U_\mathcal{B}}$ yields the temporal evolution of the guiding center, in Eq.\,\eqref{eq:gc-eom-non-covariant-X}.

The equation for the longitudinal momentum is obtained by projecting the space-like part of equation \eqref{eq:gc-eom-covariant-U} along the direction of the field lines, that is,
\begin{align}\label{eq:aii-vi}
\begin{split}
\bigg[ \frac{d}{d\tau} \big(\gamma \boldsymbol{v_E} + \gamma v_\parallel \boldsymbol{b_*} \big) \bigg] \cdot \boldsymbol{b_*} = \bigg\{ \frac{q}{mc} \Big[ \big( \gamma c + c U_\mathcal{B}^{\ 0} \big) \boldsymbol{E} + &\big(\gamma \boldsymbol{v_E} + v_\parallel \boldsymbol{b_*} + c \boldsymbol{U_\mathcal{B}} \big) \times \boldsymbol{B} \Big] 
\\
- \frac{\mu}{m} \frac{\partial \mathcal{B}}{\partial \boldsymbol{x}} - \omega_R \Big( \frac{2 \mathcal{B} \mu}{m c^2} \Big) &\big( \gamma \boldsymbol{v_E} + \gamma v_\parallel \boldsymbol{b_*} \big) \bigg\} \cdot \boldsymbol{b_*} ,
\end{split}
\end{align}
where we have used the zeroth-order on-shell condition to rewrite the radiation reaction term, i.e., $1 + |U_\mathcal{E}\vphantom{}^\nu|^2 = - 2\mathcal{B} \mu / (m c^2)$.
Most terms of equation \eqref{eq:aii-vi} vanish: from the definition of $\boldsymbol{b_*}$, we have that $\boldsymbol{b_*} \cdot \boldsymbol{v_E} = 0$ and that $\boldsymbol{b_*} \cdot d\boldsymbol{b_*}/d\tau = 0$; and, from \eqref{eq:aii-iv}, it follows that $\boldsymbol{b_*} \cdot (U_\mathcal{B}\vphantom{}^0 \boldsymbol{E} + \boldsymbol{U_\mathcal{B}} \times \boldsymbol{B}) = 0$.
Equation \eqref{eq:aii-vi} then yields $d(\gamma v_\parallel)/d\tau$, in \eqref{eq:gc-eom-non-covariant-U}.

\bibliographystyle{jpp}

\bibliography{jpp-paper}

\end{document}